\documentclass{article}
\usepackage[preprint]{neurips_2023}
\setcitestyle{numbers,square,comma}
\usepackage[utf8]{inputenc}
\usepackage[T1]{fontenc}

\usepackage{hyperref}
\hypersetup{colorlinks=true, linkcolor=[rgb]{0.12,0.23,0.53}, citecolor=[rgb]{0.12,0.23,0.53}, urlcolor=[rgb]{0.12,0.23,0.53}}
\usepackage{url}
\usepackage{booktabs}
\usepackage{multirow}
\usepackage{amsfonts,amsmath,amssymb}
\usepackage{microtype}
\usepackage{graphicx}
\usepackage{subcaption}
\usepackage{xcolor}
\usepackage{enumitem}
\usepackage{placeins}
\usepackage{float}
\usepackage[capitalize,noabbrev]{cleveref}
\usepackage{array}
\graphicspath{{figures/}}

\title{Autonomous Discovery of Quantum PDE Solvers by an\\ Agentic AI Scientific Community}

\author{%
  Luis Loo and Ulisses Braga-Neto \\[1ex]
  Department of Electrical \& Computer Engineering\\
  Texas A\&M University, College Station, TX\\
  \texttt{loo,ulisses@tamu.edu}
}

\begin{document}
\maketitle
%\lhead{Draft, October 2026. Not submitted.}

\begin{abstract}
We show that an AI scientific community, a swarm of agentic virtual laboratories that write programs and interact under citation metrics, can autonomously design quantum circuits for the solution of partial differential equations (PDE) on a noisy quantum processor. Each agentic lab has an LLM planner that writes an ansatz gate list for a variational quantum linear solver (VQLS), a numerical worker that scores the trained state under the calibrated noise model of an IBM Heron processor, and an LLM reviewer whose citations decide which programs the other labs see and which labs persist across iterations. For the 1D Poisson equation on 8 qubits, the community discovers a 5-CZ multiscale circuit that entangles only the four most significant qubits. Re-evaluated on fresh seeds and fresh instances, its error is 0.15 to 0.16, against 0.214 for brute force over 48 standard ansatze and 0.200 for random search over 80 circuits. On IBM processors the circuit wins 9 of 9 comparisons against the brute-force winner and, with readout mitigation, 23 of 24 at 8 and 10 qubits in two measurement bases; the error stays at 0.165 and 0.182 at 10 and 12 qubits, where brute force degrades or cannot be trained. An ablation with sharing removed to isolate the community effect, over 58 pre-registered seed pairs on six PDE families, finds that the community-designed circuit is better in 44, tied in 6 and worse in 8 (Wilcoxon $p<10^{-4}$); every departure from the ceiling at which isolated labs, brute force and random search converge happened in a community. Nevertheless, discoveries are rare and the community does not lower the mean error below a random search of the same size.
\end{abstract}

\section{Introduction}
Partial differential equations (PDEs) are the mathematical backbone of scientific computation, governing phenomena from fluid dynamics and heat transfer to electrostatics and quantum mechanics; their efficient numerical solution is therefore a central challenge across engineering and the physical sciences. As problem size grows and solution accuracy requirements become more strict, the design of high-performance PDE solvers has itself become a target for automation, with approaches ranging from neural architecture search to program synthesis with large language models~\citep{romeraparedes2024funsearch,novikov2025alphaevolve,assumpcao2025codeevolve}. Variational quantum algorithms (VQA) are hybrids combining parametrized quantum circuits and classical computers to do optimize the parameters~\citep{cerezo2021vqa}. VQA offers a promising route to quantum-accelerated PDE solving on today's noisy intermediate-scale quantum (NISQ) processors~\citep{preskill2018nisq}. An example of VQA is the variational quantum linear solver (VQLS)~\citep{bravoprieto2023vqls}, which solves a linear system $Ax = b$ by preparing a quantum state that is proportional to $x$. VQLS has been used in the solution of the linear system arising from PDE discretization~\citep{sato2021poisson,liu2021poisson}. 
The critical design question on NISQ processors, however, is the choice of circuit ansatz: a deeper circuit better represents the solution but accumulates hardware noise with every two-qubit gate, and the circuits currently in use employ generic hardware-efficient ansatze selected by hand or by brute-force search over a fixed gate alphabet (set of quantum gates)~\citep{li2019random}. Automating the discovery of problem-specific, noise-aware quantum circuits that exploit the mathematical structure of the PDE to minimize the number of noisy gates is therefore an open scientific problem and also a concrete test bed for agentic AI systems.

\begin{figure}[t]
\centering
\includegraphics[width=\linewidth]{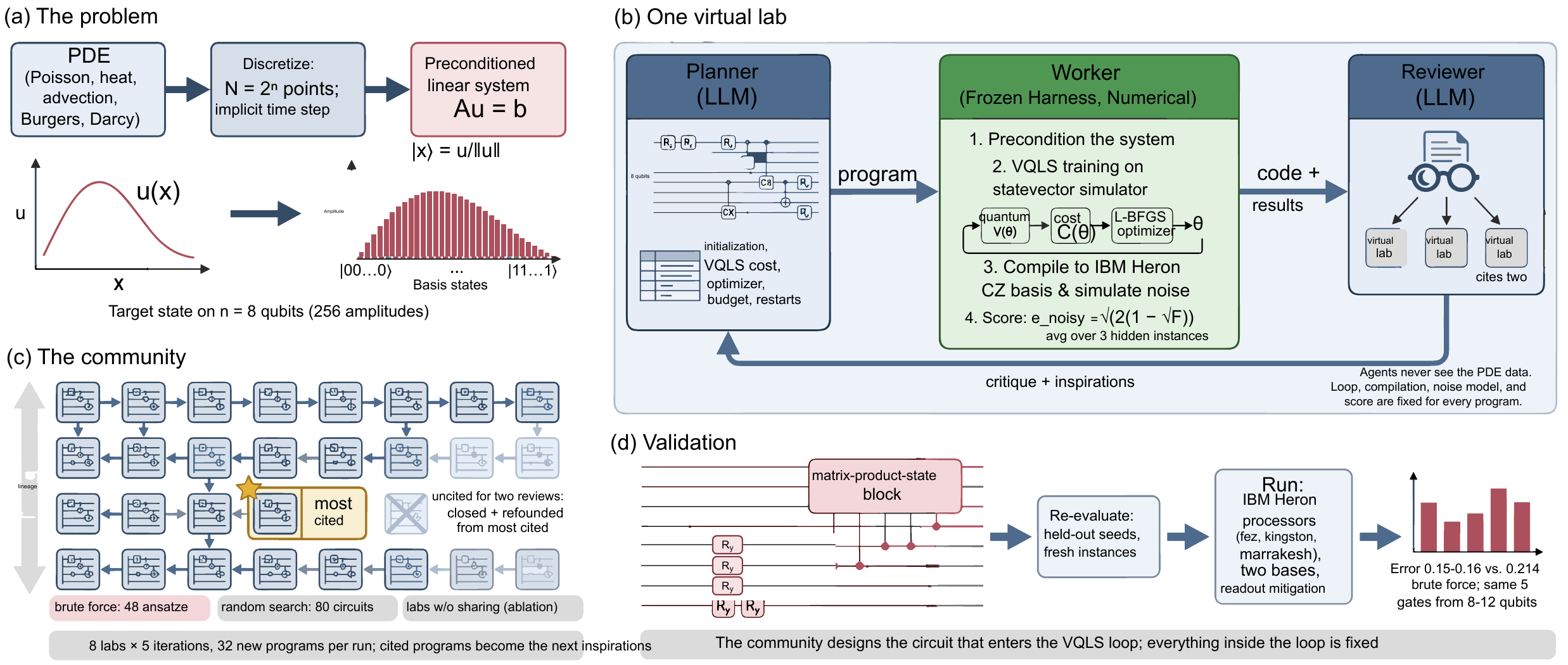}
%\vspace{1ex}
\caption{Overview. A PDE is discretized to a linear system $Au=b$ (one implicit time step for the evolution equations) and preconditioned; the normalized solution is the target state on $n$ qubits. In each virtual lab the planner writes a circuit as a program, the frozen worker trains it by VQLS on a statevector simulator (the loop of \citet{bravoprieto2023vqls}), compiles it to an IBM Heron processor and scores the noisy state, and the reviewer reads every lab's code and results and cites two. Cited programs become the inspirations of the next iteration; a lab uncited for two reviews is refounded from the most cited program. The selected circuit is re-evaluated on held-out seeds and fresh instances and run on the processors. The community designs the circuit that enters the VQLS loop; the loop, the compilation, the noise model and the score are the same for every program.}
\label{fig:overview}
\end{figure}

In this paper, we show that an AI Scientific Community~\citep{braganeto2026aicommunity,loo2026agentic} can autonomously discover novel quantum PDE solvers by writing optimized python programs that encode the quantum circuit ansatze in a VQLS to solve the linear system resulting from a discretized PDE and exploit its structure to use fewer noisy gates. The AI Scientific Community is a swarm of LLM-based virtual labs which influence each other through a citation-based economy. Successful labs persist across iterations and spawn new labs similar to themselves, while unsuccessful labs are terminated. Here, each virtual lab consists of an LLM planner that proposes a quantum circuit ansatz as a complete program, a numerical worker that executes it with a frozen harness, and an LLM reviewer whose citations choose the labs that are successful. The program that each LLM planner writes contains a list of rotation and CZ quantum gates on a line of qubits, with its training settings. The worker trains it with VQLS on a noiseless simulator, runs it on the cloud on  the IBM Heron processor, and scores the prepared state under that processor's calibrated noise model. The agents never see the PDE data; they see the description of the problem, their own history and the other labs' programs and results. 
We also investigate what using a community instead of isolated labs contributes to the discovery by executing an ablation where the same labs with the same budget are run with community sharing removed. 
Because searches of this kind are easy to fool~\citep{cawley2010overfitting,luo2025pitfalls,xu2026winners}, we compare the agentic searches, including the ablation, against brute force over the alphabet of standard ansatze and against random search with the same number of evaluations. Reported results are based on re-evaluation of the selected program on optimizer seeds and PDE instances that played no part in selecting it. In addition, the criteria of success were written before the runs~\citep{nosek2018preregistration} and we state which results were pre-registered and which were not. \Cref{fig:overview} summarizes the pipeline (details are explained in Section~\ref{Sec-method}).

%\pagebreak
\paragraph{Main contributions.}
\begin{enumerate}[leftmargin=1.5em,itemsep=2pt]
\item \textbf{A VLQS algorithm to solve PDEs using an agentic AI scientific community.} For the 1D Poisson equation on 8 qubits, the labs write a 5-CZ multiscale circuit whose noisy-state error (0.15 to 0.16 on fresh seeds and fresh instances) is lower than the best of 48 standard ansatze (0.214, 11 CZ) and the best of 80 random circuits (0.200). %Frontier-model labs reach it at the first attempt, state the mechanism (Schmidt rank two of smooth functions) and predict the number before measuring it; communities of an open 31B model reach the same regime, with the same noiseless error, in 2 of 28 pre-registered runs, through lineages of labs.
No isolated lab, no alphabet ansatz and no random search (27 seeds of 80 circuits) reached it.

\item \textbf{Validation on hardware and at scale.} The designed quantum PDE solver wins 9 of 9 comparisons against the brute-force winner on three IBM processors and, in a second campaign with readout mitigation on \texttt{ibm\_fez}, 23 of 24 instance comparisons in the computational basis and after a Hadamard layer that is sensitive to the signs of the solution, where the gap is largest (0.984 against 0.920 at 8 qubits): 11 of 12 for the five-gate circuit at 8 and 10 qubits, and 12 of 12 for a second quantum PDE solver discovered by an open community and for the design transferred to the 1D heat equation. The recipe written for any number of qubits gives 0.158, 0.165 and 0.182 at 8, 10 and 12 qubits with the same five gates, while brute force degrades to 0.233 at 10 qubits and cannot be trained within budget at 12.

\item \textbf{An ablation study to show that the agentic community outperforms isolated labs.} Against the same labs with the same budget, with community sharing removed, over 58 pre-registered seed pairs on six PDE families, the community's discovered circuit is better in 44, tied in 6 and worse in 8 (Wilcoxon $p<10^{-4}$). The gain is in the tail, not in the mean: the community's mean error is that of a random search of the same size, while every departure from the ceiling at which isolated labs, brute force and random search converge, including both rediscoveries of the 5-CZ regime, happened in a community. 
%Writing code is not the main factor by itself: communities of a 30B coder model lose to random search, and at 10 qubits the 31B labs stay at the ceiling, while the recipe sits at 0.165. The levers are a model that reasons about the problem and a mechanism that carries one lab's insight to the others.
\end{enumerate}

\section{Related Work}
\paragraph{Variational solvers and state preparation.} VQLS~\citep{bravoprieto2023vqls} and its applications to the Poisson equation~\citep{sato2021poisson,liu2021poisson} train hardware-efficient ansatze whose optimization is hampered by barren plateaus~\citep{mcclean2018barren}, in particular for global cost functions~\citep{cerezo2021cost}. That smooth functions admit low-rank quantics or matrix-product representations is well established~\citep{khoromskij2011qtt,garciaripoll2021quantuminspired}, and shallow circuits that prepare smooth states follow from it~\citep{grover2002creating,holmes2020smooth}. The circuit our labs design belongs to this family; the contribution is not the principle but that agents derived it, adapted it to the gate set, connectivity and noise of a specific processor, and beat the alternatives with it.

\paragraph{Quantum architecture search.} Differentiable and evolutionary searches over circuit structures~\citep{zhang2022dqas,du2022qas} and generative models of circuits~\citep{nakaji2024gqe} optimize over a predefined space of gates and placements. Our labs search in natural language and code, with the alphabet of standard ansatze as the brute-force control.

\paragraph{LLM agents that write code.} Program search with language models~\citep{romeraparedes2024funsearch,novikov2025alphaevolve,assumpcao2025codeevolve} has produced algorithmic discoveries, and the AI scientific community~\citep{braganeto2026aicommunity,loo2026agentic} organizes such agents as labs bound by citations. Several studies find that many agents often do no better than one at matched cost~\citep{cemri2025why,tran2026single,jwalapuram2026illusion}; our pre-registered ablation of community sharing, 58 seed pairs on a quantum task with an open model, shows that community sharing helps, through individual discoveries rather than a better average.

\section{Background}

This section defines the terms and concepts from agentic AI and from quantum computing that the rest of the paper uses. 
%Readers at home in one of the two fields can skip the corresponding subsection.

\paragraph{LLM agent.} A large language model answers a prompt once. An \emph{agent} is the same model placed in a loop: it reads a situation (the task, the results of its own previous attempts, feedback from others), writes an action, and reads what comes back. Here the action is a program and what comes back is a number produced by executing it. The model never sees the data behind that number, only its own history and the other labs' programs and results, so it cannot inspect what it is being scored on; it can reason about the problem and try again. In this paper every lab is such an agent, and its action at each iteration is one testable change to its current circuit, stated as a hypothesis and a mechanism (\cref{sec:method}).

\paragraph{AI scientific community.} An AI scientific community~\citep{braganeto2026aicommunity,loo2026agentic} organizes a swarm of agents the way a research field organizes its laboratories. Each \emph{lab} has three parts: an LLM \emph{planner} that writes the program, a numerical \emph{worker} that executes it under a fixed protocol and returns its score, and an LLM \emph{reviewer} that reads the programs and results of every lab, critiques each one and cites the two it finds most promising. The citations are the social mechanism. Cited programs become the \emph{inspirations} that the other labs see in the next iteration, so an idea found in one lab can travel to the others; a lab that goes uncited for two reviews in a row is closed and refounded from the most cited program, so lines of work that nobody builds on disappear. The same labs with the community sharing removed, no inspirations, no citations, no refounding, and a private review of each lab's own program, are the \emph{isolated labs}: the ablation that measures what the community contributes.

\paragraph{Harness.} The \emph{harness} is the fixed code that sits between the agents and the physics. It takes the program a planner wrote, trains it, compiles it to the target processor, scores the result under that processor's noise, and returns one number, the fitness. It is the same for every lab, every arm of every experiment and every control, and the agents cannot change it: they choose the circuit and its training settings, not the scoring rule, the noise model or the test instances. Its steps are given in \cref{sec:method}. Because the harness is frozen, a difference between two arms can only come from the programs they wrote.

\paragraph{Qubit.} A classical bit is 0 or 1. A \emph{qubit} is a unit vector in a two-dimensional complex space, $|\psi\rangle=\alpha|0\rangle+\beta|1\rangle$ with $|\alpha|^2+|\beta|^2=1$; its two coordinates are its \emph{amplitudes}, and a measurement returns 0 with probability $|\alpha|^2$ and 1 with probability $|\beta|^2$. A register of $n$ qubits has $2^n$ amplitudes, one per bit string, which is what makes it a natural container for a function on a grid: the normalized solution of a PDE discretized on $2^n$ points is itself a unit vector, and amplitude $j$ can hold the solution at grid point $j$. That encoding is the quantum task of this paper (\cref{sec:method}). Qubit $q$ then corresponds to bit $q$ of the grid index: the most significant qubits select a block of the grid and the least significant ones select the point inside it.

\paragraph{Quantum gates.} A \emph{gate} is a unitary operation on one or more qubits, and a \emph{circuit} is a sequence of gates; the state it prepares from $|0\cdots0\rangle$ is a vector of $2^n$ amplitudes. The single-qubit gates used here are the rotations $R_x(\theta)$, $R_y(\theta)$ and $R_z(\theta)$ about the three axes of the Bloch sphere. Their angles are the trainable parameters of a \emph{variational} circuit: a classical optimizer adjusts them until the prepared state matches a target, here until it solves the linear system in the sense of the variational quantum linear solver (VQLS)~\citep{bravoprieto2023vqls,cerezo2021vqa}.

\paragraph{Two-qubit gates: CX and CZ.} Single-qubit rotations alone prepare product states, in which every qubit is independent of the others. Correlations between qubits, \emph{entanglement}, require two-qubit gates. The \emph{controlled-X} gate (CX, also called CNOT) flips the target qubit when the control qubit is $|1\rangle$; the \emph{controlled-Z} gate (CZ) applies a phase of $-1$ when both qubits are $|1\rangle$, and is symmetric in its two qubits. The two are equivalent up to single-qubit gates. On the IBM Heron processors used here CZ is the native two-qubit gate, so every circuit is compiled to CZ before it runs, and two-qubit gates are where most of the noise enters: on current processors~\citep{preskill2018nisq} a CZ carries an error of a few parts in a thousand, roughly ten times that of a single-qubit rotation, and it can only act on physically adjacent qubits. The number of CZ gates after compilation is therefore the cost that the whole paper tracks: fewer CZ means less noise, but also less entanglement with which to represent the solution.

\paragraph{Brickwall circuits and the brickwall ceiling.} The standard way to add entanglement is a layered pattern: a layer of rotations on every qubit, then two-qubit gates on the pairs $(0,1),(2,3),\ldots$, then rotations again, then gates on the pairs $(1,2),(3,4),\ldots$, and so on. Drawn on a line of qubits the gates look like bricks in a wall, hence \emph{brickwall} ansatz; together with linear CX ladders and matrix-product-state staircases it makes up the alphabet of \emph{hardware-efficient} ansatze that variational algorithms use by default, parameterized by the number of layers and the choice of rotations (\cref{sec:method}). Such circuits spread entanglement uniformly over all qubits, whether the target state needs it or not. For the 1D Poisson equation on 8 qubits, the best of the 48 alphabet designs is a brickwall of 3 layers with $R_y$ and $R_z$ rotations and 11 CZ, with a noisy-state error of 0.214. We call this value the \emph{brickwall ceiling} of the problem: the error at which the alphabet stops improving, because every added layer lowers the noiseless error less than it raises the noise. Each PDE family has its own ceiling. In the experiments it is the reference point for every search: brute force reaches it by construction, random search lands near it (0.19 to 0.21 on Poisson), and so do most labs that search alone.

\paragraph{Matrix product states and Schmidt rank.} Cut the register between two neighboring qubits and reshape the $2^n$ amplitudes into a matrix with one row per setting of the qubits above the cut. The rank of that matrix is the \emph{Schmidt rank} of the state across the cut. A product state has rank one everywhere, and a state whose rank is at most $\chi$ across every such cut is a \emph{matrix product state} (MPS) of bond dimension $\chi$, which a short staircase of two-qubit gates can prepare. Smooth functions on a grid have low Schmidt rank across every bit cut: the coarse qubits set the shape of the function and the fine qubits only interpolate inside a block. This is the structure that the circuit discovered in \cref{sec:results} exploits, and the reason it needs five CZ gates where the alphabet uses eleven.

% \paragraph{Notation.} Throughout, \emph{error} means the noisy-state error $e_{\mathrm{noisy}}=\sqrt{2(1-\sqrt{F})}$, with $F=\langle x|\rho|x\rangle$ the fidelity between the state $\rho$ prepared under noise and the exact normalized solution $|x\rangle$, averaged over three hidden instances of the PDE (\cref{eq:err}); for a pure state it is the aligned relative $L_2$ error, so 0.15 means a 15 percent relative error. For runs on hardware, where only measurement counts are available, we report the \emph{Hellinger fidelity} between the measured distribution over grid points and the target $|x_j|^2$; it equals one for a perfect preparation.

\section{Methodology}\label{sec:method}
\label{Sec-method}

\paragraph{The quantum task.} 
 For a steady PDE (1D and 2D Poisson, Darcy flow) the discretization on $N=2^n$ grid points gives a linear system $Au=b$. For an evolution equation (heat, advection, Burgers) we take one implicit Euler time step, $(I+\Delta t\,L_h)\,u_{\mathrm{new}}=u_{\mathrm{old}}$ with $L_h$ the discretized spatial operator, which is again a linear system, with the convective term of Burgers linearized about the previous time level (\cref{app:harness}); it is the system a quantum linear solver would face at every step of a time-stepping loop. In both cases the normalized solution is encoded in the amplitudes of an $n$-qubit state $|x\rangle = u/\|u\|$. The lab's program defines a circuit $U(\theta)$ as a list of gates on $n$ qubits that sit on a line, with the vocabulary $\{R_x,R_y,R_z\}$ on one qubit and $\{\mathrm{CZ},\mathrm{CX}\}$ on two, and a training dictionary (initialization, VQLS cost, optimizer, iteration budget and restarts). The frozen worker (i) left-preconditions the symmetric systems (Poisson, heat, Darcy) with the textbook Chebyshev minimax polynomial of degree 32 on the spectral interval, after Jacobi scaling for Darcy flow, so that they are well conditioned and the design question is only the circuit, while the non-symmetric advection and Burgers systems are already well conditioned and are solved as they are (\cref{app:harness}); (ii) trains $\theta$ by VQLS on an exact statevector simulator with adjoint gradients and L-BFGS, on three hidden instances of the PDE; (iii) compiles the trained circuit to the CZ basis of an IBM Heron processor on its best chain of $n$ physical qubits and simulates it with that processor's calibrated noise model (one- and two-qubit depolarizing errors and readout errors from the device snapshot); and (iv) scores the noisy state $\rho$ against the exact solution with
\begin{equation}\label{eq:err}
e_{\mathrm{noisy}} = \sqrt{2\big(1-\sqrt{F}\big)}, \qquad F=\langle x|\rho|x\rangle,
\end{equation}
which for a pure state equals the aligned relative $L_2$ error, averaged over the three instances. The fitness is $-\log_{10} e_{\mathrm{noisy}}$. VQLS takes $A$ as a linear combination of unitaries~\citep{bravoprieto2023vqls}; the worker never forms that decomposition, because it evaluates the cost from the exact matrix on the simulator, and \cref{app:harness} counts the terms that a VQLS run on the processor would have to measure. There is no known optimal circuit: a deeper circuit lowers the noiseless error and raises the noise.

\paragraph{The community.} A swarm of $L$ labs runs for $T$ iterations from a shared seed program (four layers of $R_y$ rotations and a CZ ladder, 28 CZ). In each iteration the planner of each lab writes one testable change to its program, stated as a hypothesis and a mechanism; the worker evaluates it, asking the planner for a repair up to three times if it fails; the reviewer reads the code and results of every lab, critiques each and cites two; the cited programs become the inspirations shown to the other labs, and a lab not cited for two reviews is replaced by a lab founded from the most cited program. The ablation of sharing, the isolated labs, keeps everything identical except sharing: the same model, labs, budget, seed program and harness, but no inspirations, a private review of each lab's own program, no citations and no deaths.

\paragraph{Controls and protocol.} \emph{Brute force}: the whole alphabet of standard ansatze on a line (hardware-efficient with linear CX, brickwall, and matrix-product-state staircase; 1 to 8 layers; $R_y$ or $R_yR_z$ rotations; L-BFGS $2000\times5$), 48 designs, the best chosen on one optimizer seed. \emph{Random search}: 80 random circuits per seed (1 to 8 layers, random rotation sets, random nearest-neighbor bricks). \emph{Equal-budget random search}: the best of the first 40 of those circuits, at least the 32 new programs that a community run evaluates. \emph{Mutants}: 80 random one-to-three-edit mutants of the brute-force winner. Every arm selects its program on its own seed and is reported as the mean over four held-out optimizer seeds; selected programs are also re-evaluated on three fresh instances of the PDE. The criteria of each round were written into the launch script before it ran. Details of the harness, the prompts and the pre-registrations are in \cref{app:harness,app:prereg}.

\paragraph{Language models.} The frontier planner is Claude Opus 5.5~\citep{claude2026}, called once per lab with no tools and no access to the harness; its reviewer is Qwen3-Coder-30B. The open planners and reviewers are Qwen3-Coder-30B-A3B~\citep{yang2025qwen3,qwen2025qwen3coder30b}, a mixture-of-experts coder with about 3B active parameters, and Gemma~4 31B~\citep{gemma4}, a dense model with reasoning, both served locally with Ollama~\citep{ollama2026ollama}. On the identical first prompt, the three models give very different first circuits (\cref{tab:models}).

\begin{table}[t]\centering
\caption{The same first prompt (Poisson 1D, 8 qubits, from the 28-CZ seed), five samples per open model and three for the frontier model: noisy-state error of the proposed circuit on fresh seeds. Brute force over 48 ansatze gives 0.214.}
\label{tab:models}
\footnotesize
\begin{tabular}{@{}lccc>{\raggedright\arraybackslash}p{3.3cm}@{}}
\toprule
Planner & best / median & beats brute force & CZ & what it proposes \\
\midrule
Qwen3-Coder-30B (3B active) & 0.598 / 0.972 & 0 of 5 & 4--32 & reshuffled ladders, often untrainable \\
Gemma 4 31B (dense, reasoning) & 0.261 / 0.282 & 0 of 5 & 21--56 & expressive brickwalls, too many CZ \\
Claude Opus 5.5 (frontier) & 0.156 / 0.156 & 3 of 3 & 5 & multiscale MPS on the coarse qubits \\
\bottomrule
\end{tabular}
\end{table}

\section{Results}\label{sec:results}

\subsection{The community discovers a 5-CZ circuit that beats the alphabet and random search}\label{sec:main}

\begin{figure}[t]
  \centering
  \begin{subfigure}[t]{0.52\textwidth}
    \vspace{0pt}
    \centering
    \includegraphics[width=\linewidth]{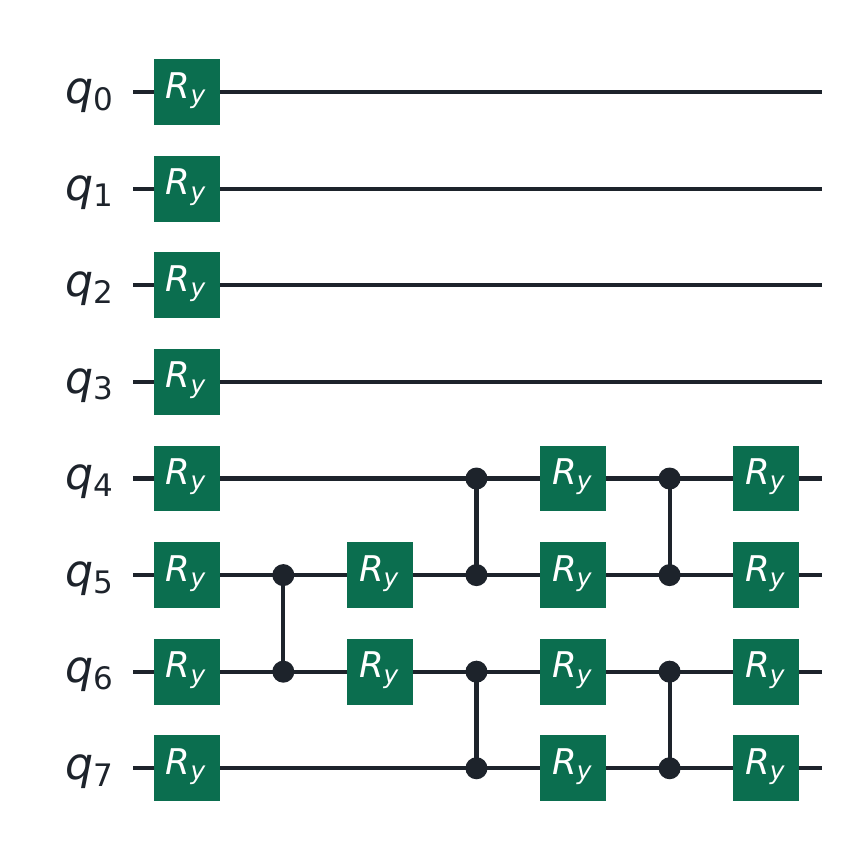}
    \caption{The circuit written by the agents for the 1D Poisson equation on 8 qubits: 5 CZ, all between chip neighbors, 18 rotations. Qubits 7 to 4 (the most significant bits of the grid index) hold a bond-dimension-2 matrix product state grown from the center pair (6,5); qubits 3 to 0 get one rotation each and no entangling gate, and train to $|+\rangle$. Noisy-state error 0.158.}
    \label{fig:circ-agents}
  \end{subfigure}\hfill
  \begin{minipage}[t]{0.45\textwidth}
    \vspace{0pt}
    \begin{subfigure}{\linewidth}
      \centering
      \includegraphics[width=\linewidth]{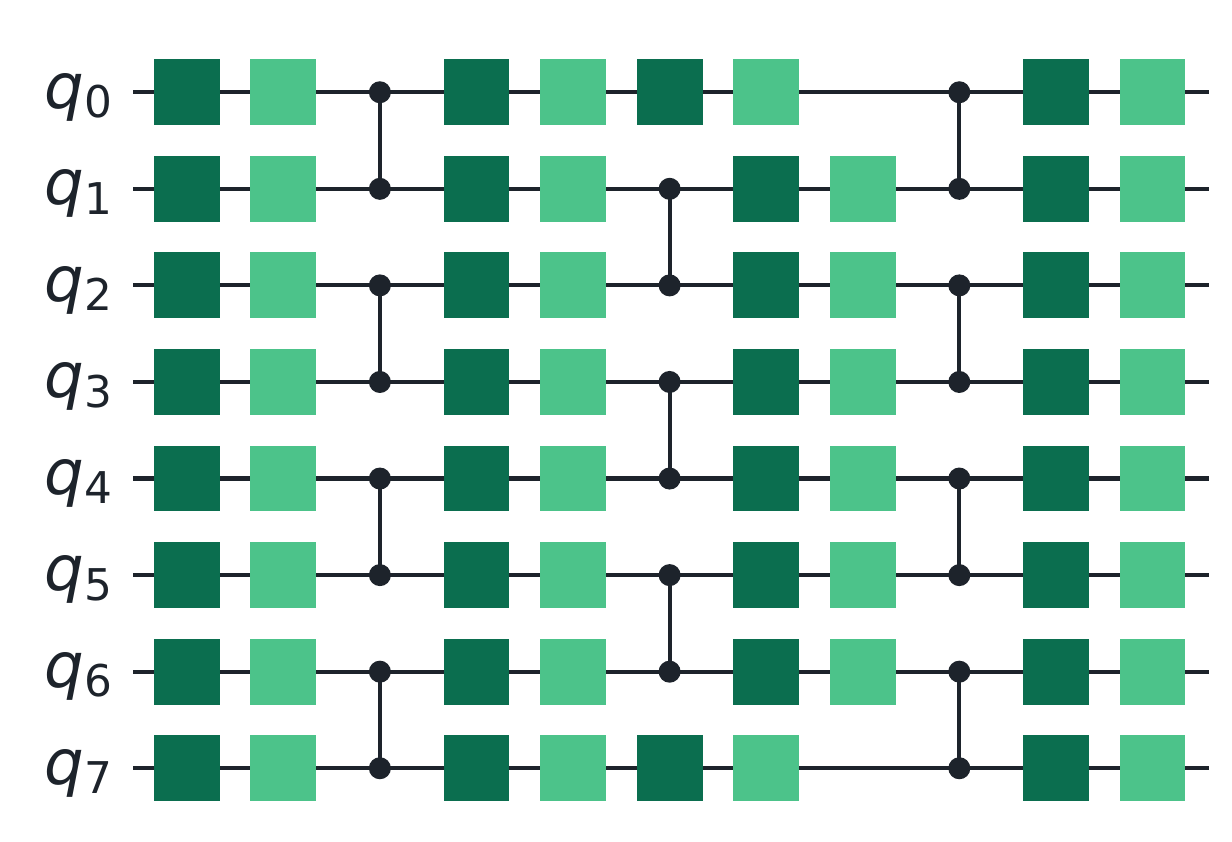}
      \caption{The brute-force winner over 48 standard ansatze (brickwall, 3 layers, $R_y$ dark and $R_z$ light boxes, CZ dots): 11 CZ, a uniform structure unrelated to the problem. Error 0.214.}
      \label{fig:circ-brute}
    \end{subfigure}\\[10pt]
    \begin{subfigure}{\linewidth}
      \centering
      \includegraphics[width=\linewidth]{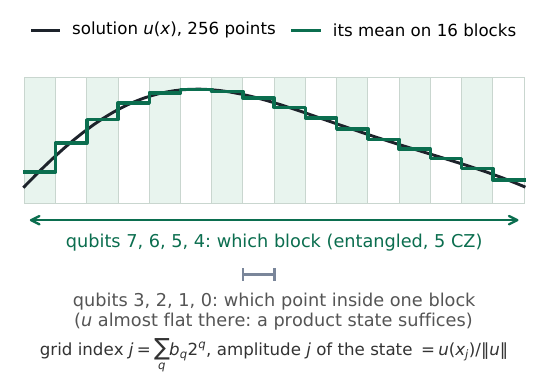}
      \caption{Why five gates suffice. Qubit $q$ is bit $q$ of the grid index: the coarse qubits select one of 16 blocks, the fine qubits the point inside a block, where a smooth solution is almost flat.}
      \label{fig:circ-mapping}
    \end{subfigure}
  \end{minipage}
  \caption{The circuits as run on \texttt{ibm\_fez} (trained angles omitted; they are kept with the project) and the mechanism behind the agents' design.}
  \label{fig:circuits}
\end{figure}
\begin{figure}[t]\centering
\includegraphics[width=0.78\linewidth]{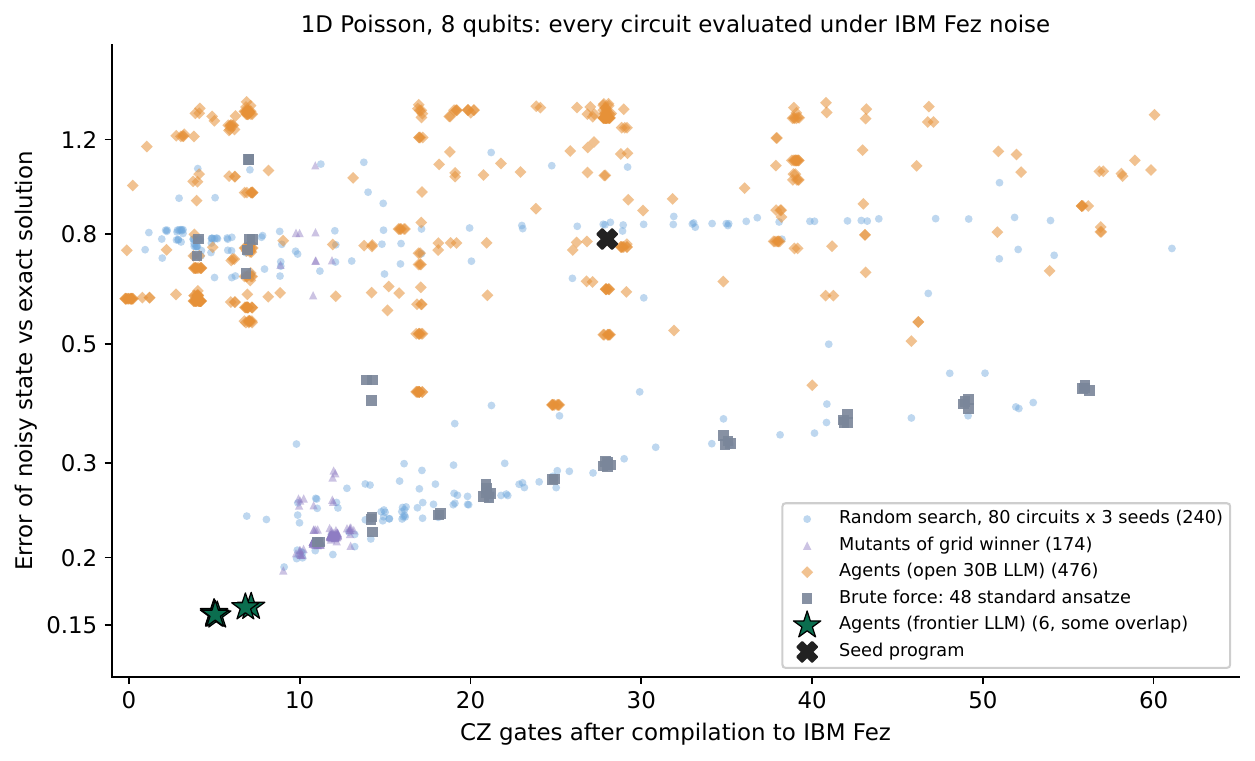}
\caption{Every circuit evaluated for the 1D Poisson equation on 8 qubits, scored under the calibrated noise model of \texttt{ibm\_fez} (each point on the seed of its own search). The programs of the frontier-model labs (stars) leave the frontier formed by brute force, random search and mutants.}
\label{fig:pareto}
\end{figure}

\Cref{fig:pareto} shows every circuit evaluated for the 1D Poisson equation ($-u''=f$, $u(0)=u(1)=0$, smooth random sources, 256 interior points, condition number 26{,}768 before preconditioning) under the noise model of \texttt{ibm\_fez}: 240 random circuits, 174 mutants, 476 programs of Qwen3-Coder labs, the 48 standard ansatze and the programs of the frontier labs. The brute-force and random-search frontier sits at 0.19 to 0.21 with 9 to 11 CZ. The frontier-model labs sit alone at 5 CZ and 0.156.

\paragraph{The design.} \Cref{fig:circuits} shows the circuit next to the brute-force winner. The first program of the first frontier lab reads, in its own words: the solution is dominated by a $\sin(\pi x)$-like bump, and $\sin(a j + b)$ has Schmidt rank exactly two across every bit cut, so the coarse profile on 16 blocks of 16 points is prepared on the four most significant qubits as a bond-dimension-2 matrix product state grown from the center (one CZ on the center pair, then two 2-CZ real isometries outward in parallel), while the four least significant qubits, which resolve 1 to 8 grid points where the solution is almost flat, get one $R_y$ each and no entangling gate. The lab predicted a noiseless error of about 0.07 and a noisy error of 0.15 to 0.18 before the program was evaluated; the harness returned 0.083 and 0.158. The circuit has 5 CZ, all between chip neighbors, in three CZ layers, and 18 angles; the gate list is in \cref{app:circuit}.

\paragraph{Reproducibility and generalization.} Two further independent samples of the planner on the identical prompt, outside any community, reach the same principle with different constructions (a top-down staircase) and the same numbers: 0.1563 and 0.1565 on fresh seeds, 0.149 on fresh instances, with the same noiseless error of 0.083, the representation limit of this family. Inside the community, a second lab trimmed two gauge rotations (0.156, depth 15 instead of 19), and two labs independently extended the MPS by one qubit (7 CZ): the noiseless error halves to 0.047 but the two extra gates cost more noise than they save (0.162), which identifies the number of CZ as the binding constraint at this noise level. Communities of the open model Gemma 4 31B, in the pre-registered rounds of \cref{sec:community}, reached the same regime in 2 of 28 Poisson runs with two constructions: 5 CZ on qubits 4 to 7 (seed 2024: 0.158 on held-out seeds, 0.149 on fresh instances) and a three-layer brickwall of 6 CZ on qubits 3 to 7 (seed 1003: 0.168 and 0.161), both with a product state on the fine qubits and the same noiseless error of 0.083 as the frontier design. \Cref{tab:main} summarizes the comparison.

\begin{table}[t]\centering
\caption{1D Poisson, 8 qubits: noisy-state error of the selected circuit of each method, mean over four fresh optimizer seeds and, where evaluated, over three fresh PDE instances. Lower is better.}
\label{tab:main}
\small
\begin{tabular}{lccc}
\toprule
Method & fresh seeds & fresh instances & CZ \\
\midrule
Frontier-model labs (community lab 0, first attempt) & 0.158 & 0.150 & 5 \\
Frontier-model labs (lab 1, gauge rotations removed) & 0.156 & 0.148 & 5 \\
Independent frontier samples A, B (no community) & 0.156, 0.157 & 0.149, 0.149 & 5 \\
Open 31B community, seed 2024, by lineage (\cref{sec:community}) & 0.158 & 0.149 & 5 \\
Open 31B community, seed 1003, by lineage & 0.168 & 0.161 & 6 \\
Open 31B isolated labs, best of 28 seeds (sharing removed) & 0.190 & 0.286 & 9 \\
Random search, 80 circuits (3 seeds; 24 more in \cref{tab:pool}) & 0.200 & 0.192 & 9--10 \\
Mutants of the brute-force winner (mean of 3 seeds) & 0.199 & -- & 9--10 \\
Brute force, 48 standard ansatze (brickwall, 3 layers) & 0.214 & 0.209 & 11 \\
Qwen3-Coder-30B communities (best of 3 seeds) & 0.385 & 0.515 & 25 \\
Seed program & 0.783 & -- & 28 \\
\bottomrule
\end{tabular}
\end{table}

\begin{figure}[t]\centering
\includegraphics[width=\linewidth]{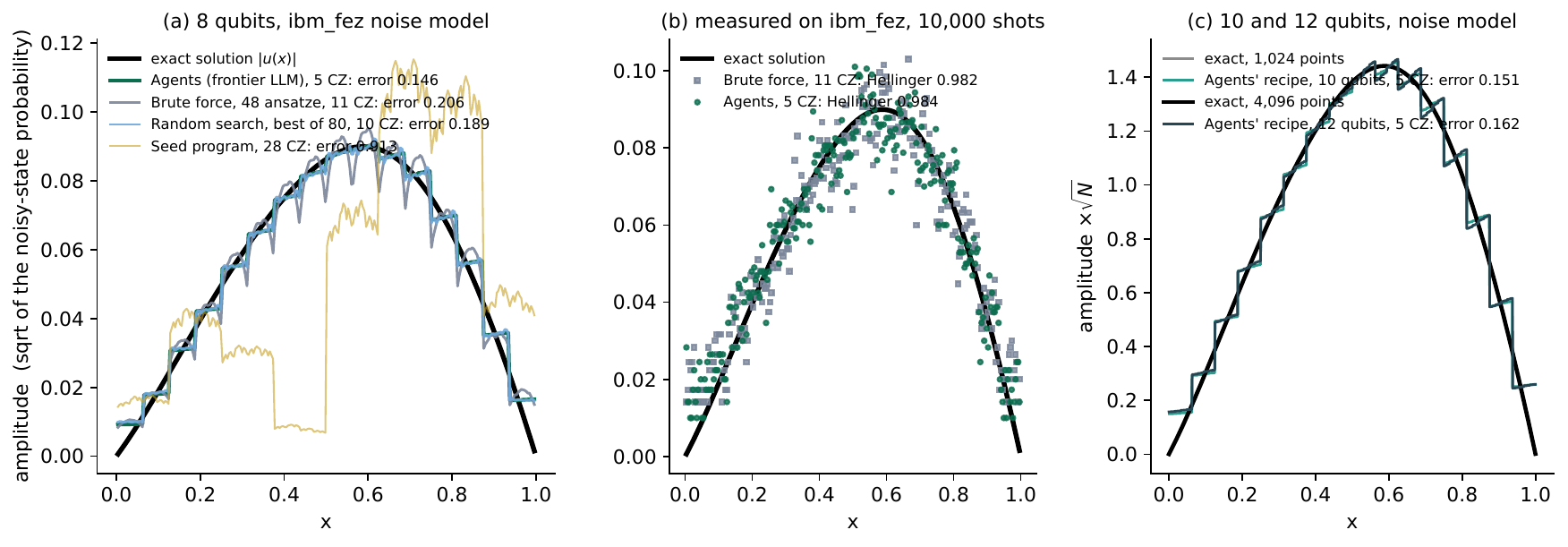}
\caption{What the circuits prepare, 1D Poisson, instance 0. (a) Eight qubits under the \texttt{ibm\_fez} noise model: the exact normalized solution and the magnitude of the noisy state (square root of the diagonal of $\rho$) prepared by the agents' 5-CZ circuit, the brute-force winner (11 CZ), the best random circuit (10 CZ) and the seed program (28 CZ), with the angles of the held-out re-evaluation. (b) The agents' and brute-force circuits read out from \texttt{ibm\_fez} (square root of the measured probability, 10{,}000 shots). (c) The agents' recipe at 10 and 12 qubits under the noise model (amplitudes scaled by $\sqrt{N}$ to put the two grids on one scale): the 16 blocks do not change with the grid, so neither does the error.}
\label{fig:solutions}
\end{figure}

\paragraph{What the circuits prepare.} \Cref{fig:solutions} shows the states themselves. The agents' state is constant on 16 blocks of 16 points: the coarse profile of the solution is right and the fine structure inside a block is left flat, which is exactly what the mechanism of \cref{fig:circ-mapping} predicts and what bounds the error at 0.15. The brute-force and random circuits follow the fine structure a little better but pay for their two-qubit gates with noise, and the seed program does not prepare the solution at all. The same picture holds on the real processor and, with the same five gates, at 10 and 12 qubits. The error of 0.15 splits into two parts of similar size: the block-constant representation costs about 0.08 (the noiseless error of the circuit), and the noise of the processor adds the rest; two more CZ halve the first part (0.047) but the noise they add cancels the gain (0.162).

\subsection{Hardware: three processors, two bases and readout mitigation}\label{sec:hardware}
\begin{figure}[t]\centering
\includegraphics[width=0.49\linewidth]{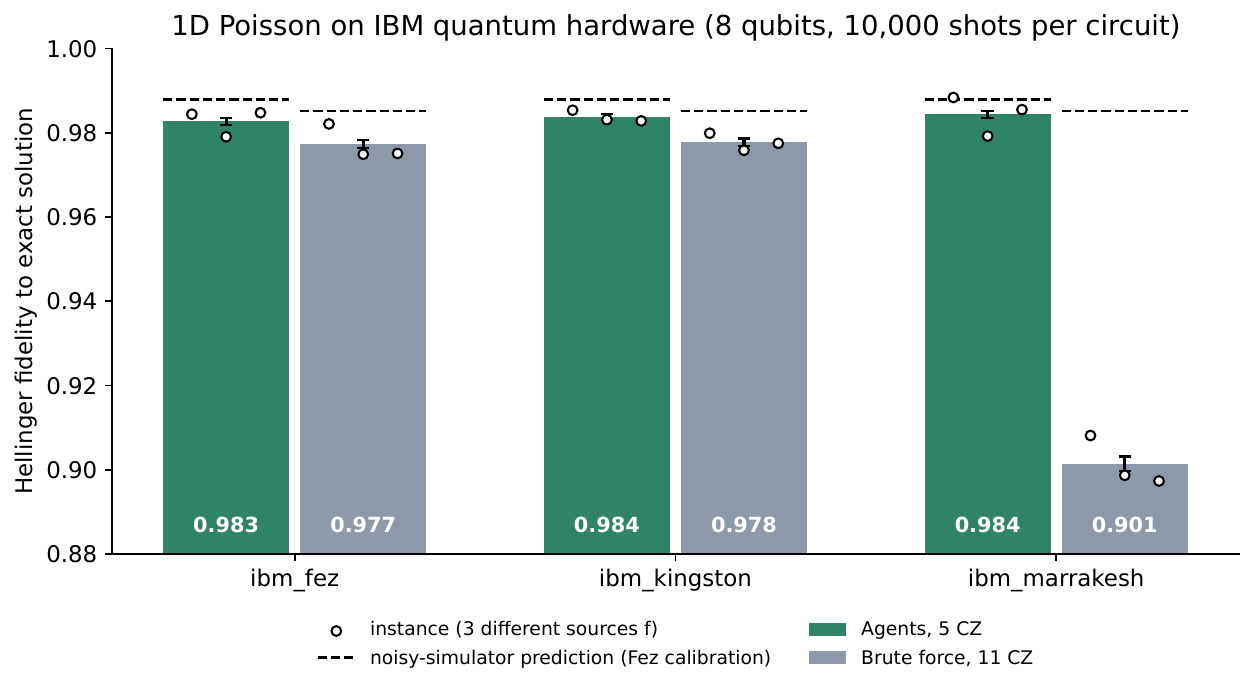}\hfill
\includegraphics[width=0.49\linewidth]{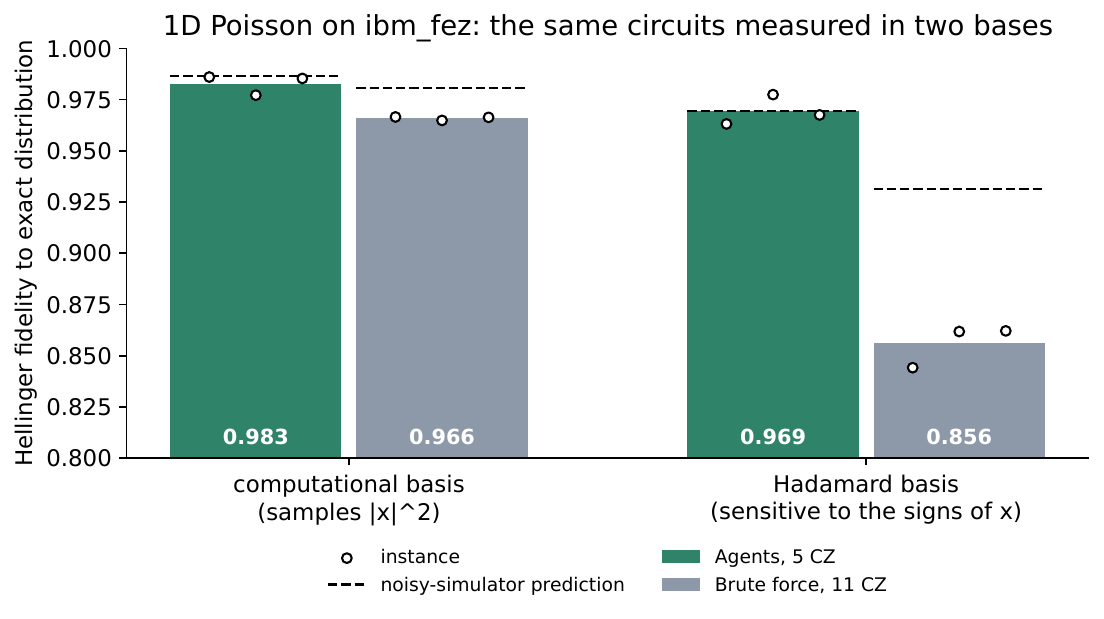}
\caption{Left: Hellinger fidelity of the measured distribution to $|x|^2$ on three IBM processors (bars: mean over the three instances; points: instances; dashes: noisy-simulator prediction). Right: on \texttt{ibm\_fez}, the same circuits measured in the computational basis and after a Hadamard layer, whose distribution depends on the signs of $x$.}
\label{fig:hardware}
\end{figure}

We ran the trained circuits of the frontier lab and of the brute-force winner, for the three Poisson instances, on \texttt{ibm\_fez}, \texttt{ibm\_kingston} and \texttt{ibm\_marrakesh} (IBM Heron r2, 156 qubits), 10{,}000 shots per circuit, one job per device, and compared the measured distribution with $|x|^2$ by the Hellinger fidelity (\cref{fig:hardware}). The agents' circuit wins all 9 comparisons, with 0.983, 0.984 and 0.984 against 0.977, 0.978 and 0.901; on \texttt{ibm\_marrakesh} the brute-force circuit used two physical qubits that the agents' circuit does not touch, and the calibration published an hour earlier showed nothing wrong with them, so the drop is most likely drift after calibration. The agents' circuit is less exposed: fewer CZ, and its four fine qubits interact with nothing, so the compiler places them on the best isolated qubits of the device.

A measurement in the computational basis only samples $|x_j|^2$. Repeating the job on \texttt{ibm\_fez} with a layer of Hadamards before measurement samples the squared Walsh-Hadamard transform of $x$, which changes if the signs are wrong (\cref{fig:hardware}, right). In this basis the agents' circuit measures exactly what the noisy simulator predicts (0.969 against 0.969), whereas the brute-force circuit falls to 0.856 against a prediction of 0.932. The agents' advantage grows when the signs matter.

\paragraph{Readout mitigation, 10 qubits and two more circuits.} A second campaign on \texttt{ibm\_fez} (two jobs, 15{,}000 shots per circuit and instance) adds tensored readout mitigation (a $2\times2$ confusion matrix per qubit from two calibration circuits, inverted and projected onto the simplex), the 10-qubit versions of both circuits on a chain of ten physical qubits, the 6-CZ circuit discovered by the open community of seed 1003 (\cref{sec:community}) and the Poisson design retrained on the 1D heat equation against the brute-force winner of that family (\cref{tab:hardware}). The agents' circuits win 23 of the 24 instance comparisons, raw and mitigated alike. Mitigation moves the computational-basis fidelities by at most 0.002 and raises the Hadamard-basis fidelity of every circuit, the agents' 8-qubit circuit from 0.970 to 0.984 and the brute-force one from 0.908 to 0.920: the readout errors of the chain (0.01\% to 2.7\% per qubit) hid part of the agents' advantage and created none of it. At 10 qubits the two circuits are within 0.002 in the computational basis (2 of 3 for the agents) and 0.055 apart after the Hadamard layer (3 of 3). The design transferred to the heat equation, 0.99 in both bases after mitigation, beats the 11-CZ brute-force winner of that family in all six comparisons, by 0.025 in the sign-sensitive basis.

\begin{table}[t]\centering
\caption{Second hardware campaign on \texttt{ibm\_fez} with readout mitigation: Hellinger fidelity of the measured distribution to the target, mean over the three instances, raw and (in parentheses) with tensored readout mitigation; the prediction of the noisy simulator (computational basis raw, Hadamard basis mitigated); and the number of instances, of 3, in which the agents' circuit beats the brute-force winner of its block, raw / mitigated. $Z$: computational basis; $X$: after a Hadamard layer.}
\label{tab:hardware}
\footnotesize
\setlength{\tabcolsep}{4pt}
\begin{tabular}{@{}lccccccc@{}}
\toprule
Circuit & CZ & $Z$ raw (mit.) & $X$ raw (mit.) & sim.\ $Z$ & sim.\ $X$ & wins $Z$ & wins $X$ \\
\midrule
\multicolumn{8}{@{}l}{\emph{1D Poisson, 8 qubits, job 1}} \\
agents' design (\cref{fig:circ-agents}) & 5 & 0.984 (0.985) & 0.970 (0.984) & 0.987 & 0.989 & 3/3 / 3/3 & 3/3 / 3/3 \\
brute force, brickwall & 11 & 0.980 (0.980) & 0.908 (0.920) & 0.984 & 0.966 & & \\
\multicolumn{8}{@{}l}{\emph{1D Poisson, 10 qubits, job 1}} \\
agents' recipe & 5 & 0.968 (0.966) & 0.941 (0.973) & 0.972 & 0.984 & 2/3 / 2/3 & 3/3 / 3/3 \\
brute force, brickwall & 14 & 0.966 (0.964) & 0.888 (0.918) & 0.970 & 0.954 & & \\
\multicolumn{8}{@{}l}{\emph{1D Poisson, 8 qubits, job 2}} \\
open community, seed 1003 & 6 & 0.984 (0.985) & 0.968 (0.977) & 0.988 & 0.986 & 3/3 / 3/3 & 3/3 / 3/3 \\
brute force, brickwall & 11 & 0.979 (0.980) & 0.924 (0.932) & 0.984 & 0.968 & & \\
\multicolumn{8}{@{}l}{\emph{1D heat, 8 qubits, job 2}} \\
Poisson design, retrained on heat & 5 & 0.990 (0.990) & 0.985 (0.989) & 0.990 & 0.992 & 3/3 / 3/3 & 3/3 / 3/3 \\
brute force of the heat family & 11 & 0.987 (0.988) & 0.958 (0.964) & 0.990 & 0.979 & & \\
\bottomrule
\end{tabular}
\end{table}

\subsection{Scaling: the same five gates at 10 and 12 qubits}\label{sec:scaling}
\begin{figure}[t]\centering
\includegraphics[width=0.72\linewidth]{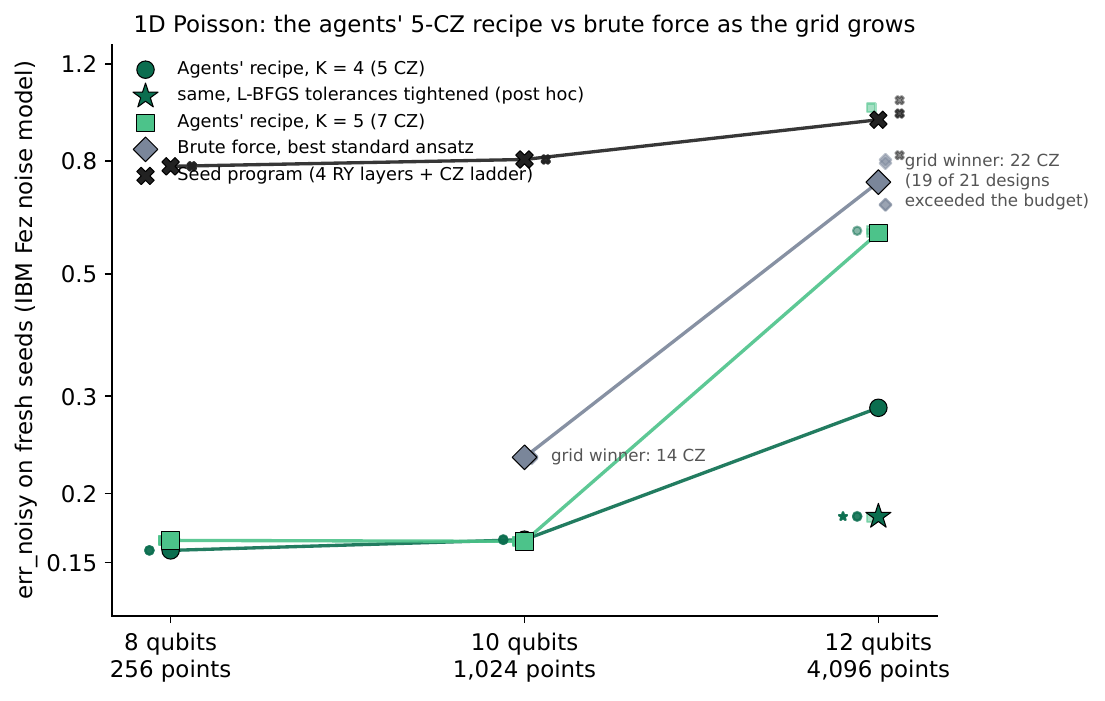}
\caption{Noisy-state error on fresh seeds against the number of qubits: the agents' recipe with 5 and 7 CZ, the brute-force winner and the seed program. Small markers are individual seeds; the star is the recipe with tightened optimizer tolerances (post hoc).}
\label{fig:scaling}
\end{figure}

The recipe is defined for any $n$: the MPS on the $K$ most significant qubits, one $R_y$ on each finer qubit. Its logic predicts that neither the block-constant error (16 coarse blocks) nor the noise (5 CZ) grows with $n$, while a alphabet ansatz needs more layers as $n$ grows. We pre-registered this hypothesis and tested it at 10 and 12 qubits (1{,}024 and 4{,}096 points) against brute force over 21 standard ansatze, with the classical preconditioner scaled (degree 128 and 512) so that the preconditioned condition number stays near 25 as at 8 qubits; this cost is not charged, a limitation we return to. At 10 qubits the recipe gives 0.165 (K=4, 5 CZ) and 0.164 (K=5, 7 CZ), the brute-force winner 0.233 with 14 CZ. At 12 qubits, 19 of the 21 alphabet designs exceed the training budget of 10 minutes per instance and the two that finish give 0.67 and 0.93; the recipe trains to 0.182 whenever the optimizer converges, but with scipy's default L-BFGS tolerances it stalls at the first iteration on some seeds, because with 4{,}096 amplitudes the initial gradient of the global cost falls below the projected-gradient tolerance (\cref{fig:scaling}). With tightened tolerances, a post hoc change of the harness that we report as such, the recipe converges on 5 of 5 seeds to $0.1817\pm0.0001$. The recipe with K=5 exceeds the training budget at 12 qubits.

\paragraph{Open labs at 10 qubits.} The recipe exists at 10 qubits; do the open labs find it? In a pre-registered round (4 seeds, community against isolated labs with the same budget; a run discovers if its held-out error is at most 0.190) neither arm did: the community's selected circuits score 0.226 to 0.261 and the isolated labs' 0.230 to 0.263, all brickwall-like circuits of 13 to 21 CZ on all ten qubits, against 0.233 for brute force (14 CZ), 0.211 to 0.225 for random search over 80 circuits and 0.165 for the recipe. The community is better in 2 of the 4 pairs. At this size the 31B model proposes expressive circuits and never the sparse design: what its communities discovered at 8 qubits they do not discover again at 10.

\subsection{What the community contributes: a pre-registered ablation over 58 seed pairs}\label{sec:community}
\begin{figure}[t]\centering
\includegraphics[width=\linewidth]{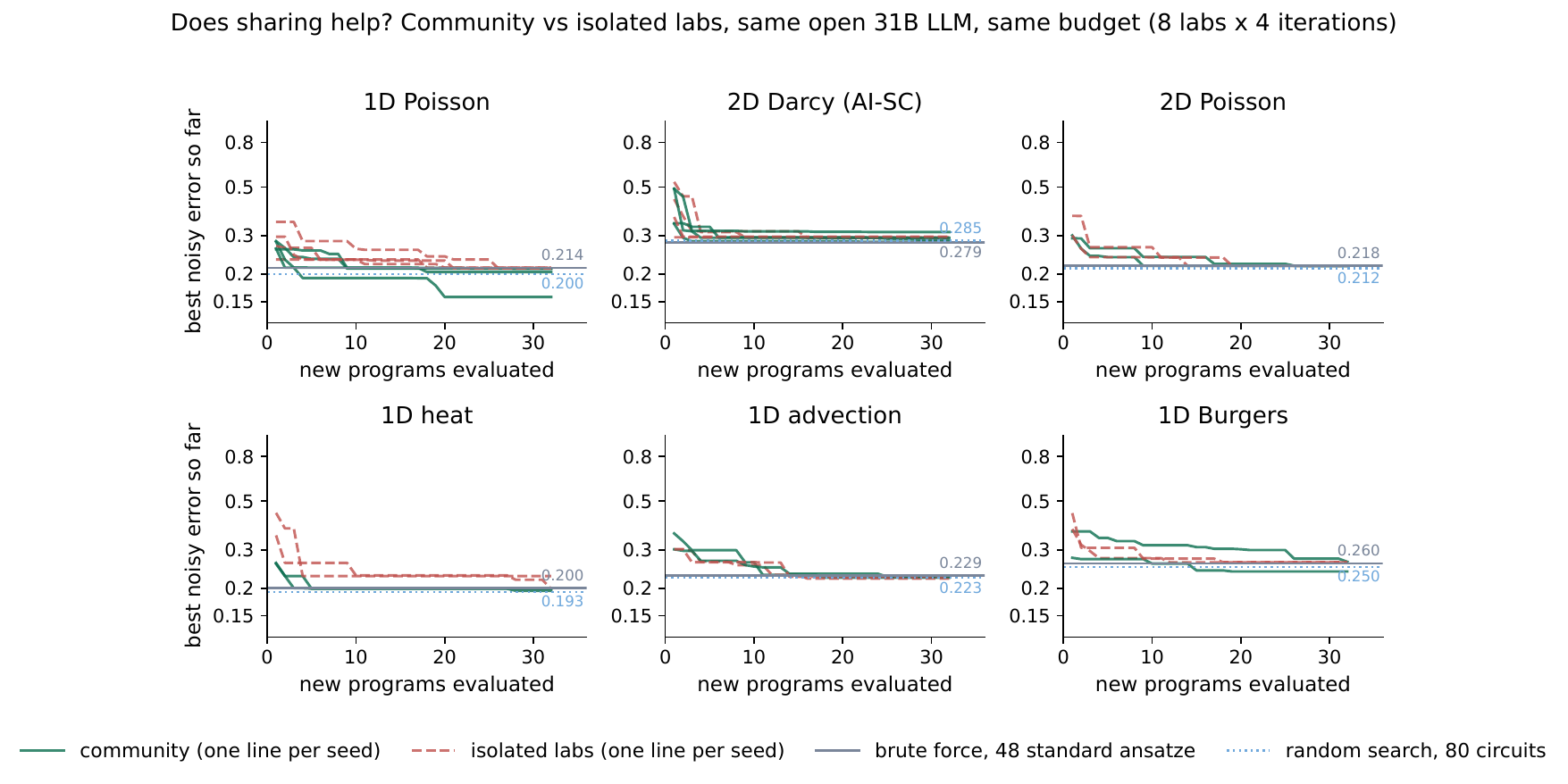}
\caption{First round, 16 pairs: best noisy-state error so far (run seed) after $k$ new programs, community (solid) against isolated labs (dashed), one line per seed and problem, with the brute-force and random-search references.}
\label{fig:community}
\end{figure}

With the frontier model the first attempt already solves the problem, so the community has nothing to add on Poisson; with Qwen3-Coder, labs copy or break each other's programs. Gemma 4 31B sits between the two (\cref{tab:models}): its first circuits are good but improvable, the regime in which learning from others could matter. We therefore ran, with Gemma 4 and a budget of 32 new programs per run, a community of 8 labs against the same 8 labs with community sharing removed, on six PDE families, in four pre-registered rounds (\cref{tab:rounds}; \cref{fig:community} shows the first round). The first round (16 seed pairs: 1D Poisson and 2D Darcy flow with 4 seeds each, 2D Poisson, 1D heat, 1D advection and 1D Burgers with 2) set the criterion that the community wins at least 12 pairs, and failed it: 8 wins, 4 ties, 4 losses, Wilcoxon one-sided $p=0.055$. Three replication rounds followed, each with its criterion written before it ran: 12 Poisson and 4 Burgers seeds (primary criterion: the rate of discovery of the 5-CZ regime, a held-out error of at most 0.170); 4 seeds each of heat, advection and 2D Poisson and 2 of Darcy (primary: the pooled paired test); and 12 more Poisson seeds (primary: discoveries that also hold on fresh instances). Every selected circuit is reported on four held-out optimizer seeds and on three fresh PDE instances, next to brute force, random search over 80 circuits and the equal-budget random search over 40.

\begin{figure}[t]\centering
\includegraphics[width=0.6\linewidth]{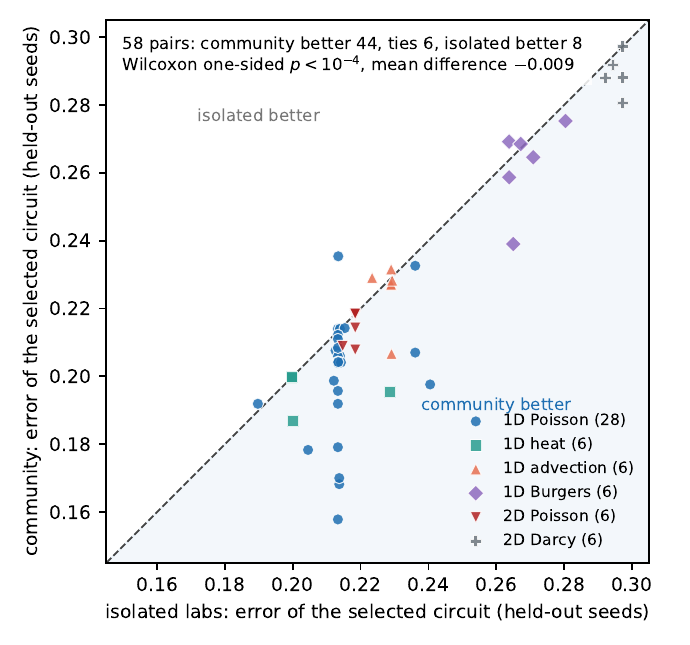}
\caption{All 58 seed pairs of the four rounds: held-out error of the circuit selected by the community against that of the circuit selected by the same labs without community sharing, one point per pair. Points below the diagonal favor the community. The isolated labs cluster at the brickwall ceiling of each family (0.213 on 1D Poisson); the community's departures from it are the large wins.}
\label{fig:pairs}
\end{figure}

\paragraph{Result.} Over the 58 pairs the community's circuit is better in 44, tied in 6 (both arms selected the same circuit) and worse in 8; the mean paired difference is $-0.009$ and the median $-0.005$ in its favor, Wilcoxon one-sided $p<10^{-4}$, sign test $p<10^{-4}$ (\cref{fig:pairs}, \cref{tab:pool}; every pair in \cref{tab:pairs}). The direction is the same in every family (24--1--3 on Poisson, 4--2--0 on heat and on 2D Poisson, 4--0--2 on advection and on Burgers, 4--1--1 on Darcy) and in every round (8--4--4, then 10--0--2 and 2--0--2, 12--2--0 and 12--0--0). On fresh instances the community is better in 38 pairs, tied in 5 and worse in 15 ($p=0.002$). Of the pre-registered criteria, the paired test passed in the round where it was primary, the first round's criterion of 12 wins failed as stated above, and the two discovery-rate criteria failed (below).

\paragraph{Where the difference comes from.} The isolated labs converge to the brute-force brickwall: on Poisson, 23 of 28 isolated runs select a circuit within 0.004 of the three-layer brickwall (0.213), the ceiling at which brute force and random search also sit, and the community's selected circuit is below that ceiling in 22 of 28 runs. The community's wins are its departures from the ceiling (0.158, 0.168, 0.170, 0.178, 0.179 and 0.192 on held-out seeds); the isolated labs' wins are small, $+0.001$ to $+0.006$, except one of $+0.022$ on Darcy and one of $+0.022$ on Poisson. Isolated labs do state the hypothesis behind the design (the lab of Poisson seed 1004 wrote that \emph{``smooth PDE solutions are dominated by low-frequency components, which in amplitude encoding are represented by correlations among the MSBs''} and pruned its circuit to 9 CZ on qubits 3 to 7, 0.190), but each lab tests it once, from the 28-CZ seed, and its reviewer sees no other program; in a community the pruned program is cited, shown to the other labs and pruned again.

\begin{figure}[t]\centering
\includegraphics[width=0.5\linewidth]{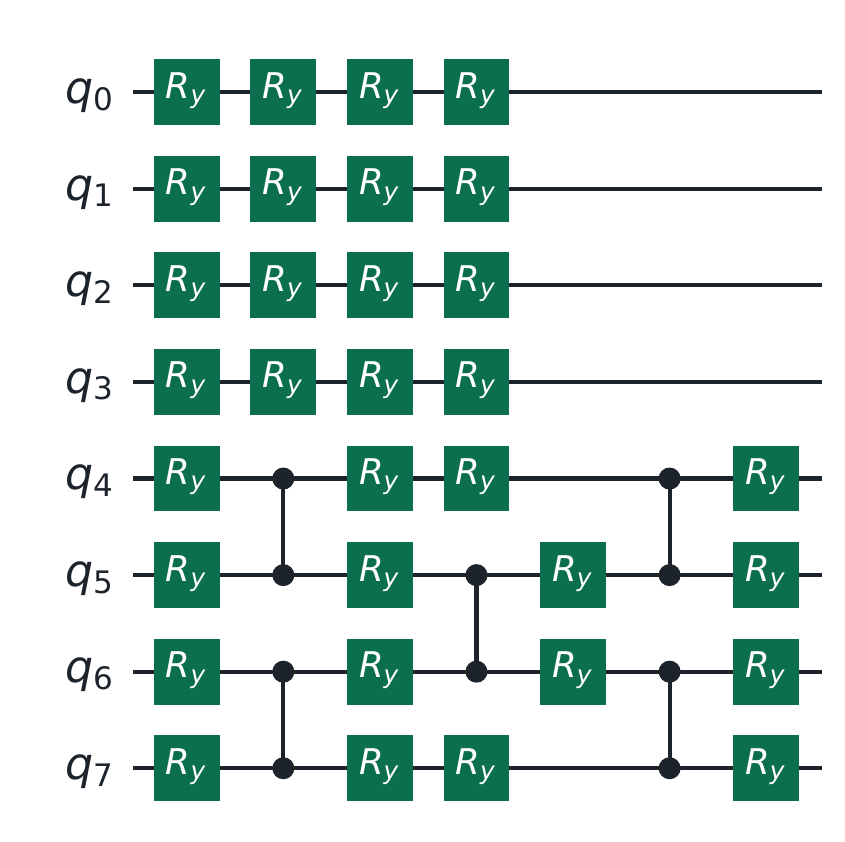}
\caption{The circuit found by the open-model community (Gemma 4, Poisson, seed 2024, iteration 3): the same design as \cref{fig:circ-agents}, 5 CZ on qubits 7 to 4 only and a product state on qubits 3 to 0, reached through a lineage of three labs. Error 0.158 on fresh seeds.}
\label{fig:gemma-circuit}
\end{figure}

\paragraph{The lineages.} In the Poisson seed 2024, a lab of iteration 1 pruned the ladder to 9 CZ (0.192); a lab of iteration 2 built on it (0.199); in iteration 3 a third lab combined two cited programs and wrote: \emph{``restrict entanglement to the subset \{4,5,6,7\} \ldots the lowest-frequency modes are encoded in the most significant qubits''}, reaching the 5-CZ design of the frontier model with the identical held-out error, 0.158 (\cref{fig:gemma-circuit}). In seed 1003 the idea entered in iteration 1, when lab 4 wrote a \emph{``hierarchically decaying entanglement structure that prioritizes the most significant qubits''} and fell from 0.78 to 0.30 while the seven other labs stayed near 0.77; by iteration 2 seven of the eight labs cited it and four labs had been refounded from its program; in iteration 3 two labs tapered the entanglement to the most significant qubits with 10 CZ (0.191); in iteration 4 a lab founded from lab 4 combined the two cited programs (10 and 8 CZ) and wrote \emph{``reducing the entanglement budget further to 6 CZ gates while maintaining 5 layers of rotations will lower the hardware noise floor without significantly sacrificing the expressivity needed for smooth Poisson solutions''}: a three-layer brickwall of 6 CZ on qubits 3 to 7 with a product state on qubits 0 to 2, 0.168 on held-out seeds and 0.161 on fresh instances, the circuit that then won 6 of 6 on \texttt{ibm\_fez} (\cref{tab:hardware}). All 28 isolated Poisson runs ended at 0.190 or above, 23 of them at the brickwall.

\paragraph{Discoveries are rare.} The pre-registered discovery criterion, a held-out error of at most 0.170, the regime of the 5-CZ design that no alphabet ansatz or random selection reaches, was met by 3 of 28 community runs and 0 of 28 isolated runs (Fisher one-sided $p=0.12$); requiring the error to hold on fresh instances as well, by 2 of 28 against 0 ($p=0.25$). Both criteria fail: at about one discovery in ten runs, the difference between the arms needs several hundred runs to be demonstrated, and we report the counts. The third candidate (seed 1012, 7 CZ, 0.170) rises to 0.273 on fresh instances: a circuit selected on three instances can fit them. The same happened to three other community winners (seeds 1008, 1010 and 2008: from 0.196, 0.179 and 0.233 to 0.29, 0.28 and 0.33) and to two isolated winners (seeds 1004 and 1006: from 0.190 and 0.215 to 0.29 and 0.32), six of the 56 Poisson runs. On advection both arms rise from 0.21 to 0.23 on held-out seeds to 0.26 to 0.39 on fresh instances in every run, which points to the instances rather than to the circuits.

\paragraph{Against random search.} Over the 42 pairs that have random controls, the community's mean held-out error (0.215) is that of the equal-budget random search (0.219; the community is better in 25 pairs, tied in 1 and worse in 16, sign test $p=0.11$) and above that of random search over 80 circuits (0.212; random is better in 25 of the 42); the isolated labs are worse than both (0.224). On average, then, the community does not search better than chance. What it does, and random search does not, is reach the tail: the best of the 27 random selections over 80 Poisson circuits scores 0.172 on held-out seeds, none in the 5-CZ regime.

\paragraph{Is the design Poisson-specific?} A pre-registered transfer test retrained the 5-CZ design (the recipe, and the community's program of seed 2024 with its own training settings) on the other five families and compared it with the brute-force winner of each. On the 1D heat equation it wins, 0.152 against 0.200 (and on hardware, \cref{tab:hardware}); on 1D advection the community's program wins (0.212 against 0.229) and the recipe loses (0.311); on Burgers (0.293 against 0.260), 2D Poisson (0.391 against 0.218) and Darcy (0.450 against 0.279) it loses by a wide margin. The verdict written before the test, that the design is Poisson-specific, is the one we report; mechanistically it transfers to smooth one-dimensional solutions and cannot work in two dimensions, where the four most significant qubits index the row of the $16\times16$ grid and a product state on the four column qubits makes the field separable, a row profile times one fixed column profile, which the solutions of the 2D families are not.

\begin{figure}[t]\centering
\includegraphics[width=\linewidth]{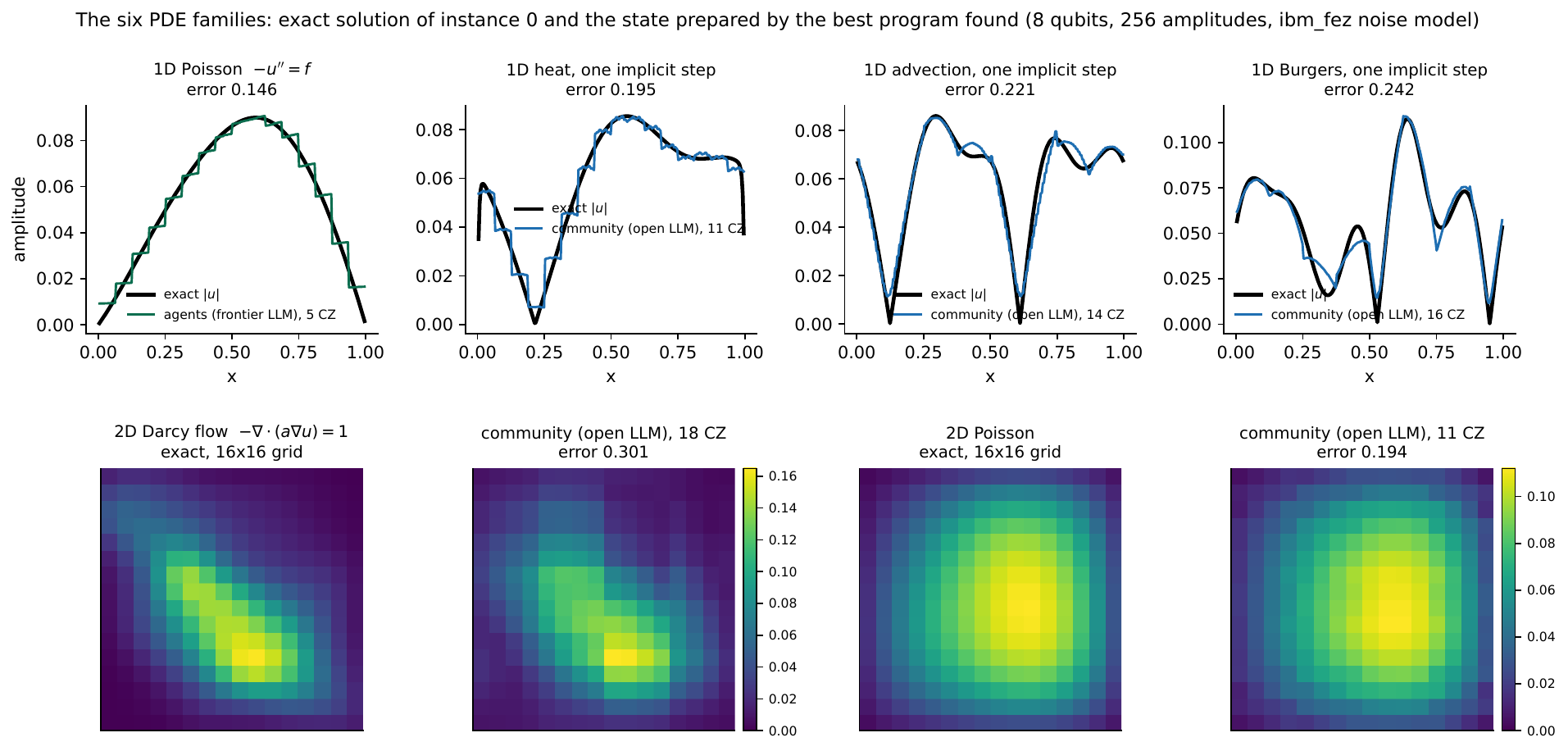}
\caption{The six PDE families at 8 qubits (256 amplitudes), hidden instance 0, under the \texttt{ibm\_fez} noise model: the exact normalized solution and the state prepared by the best program found for the family (1D Poisson: the frontier labs' circuit of \cref{fig:circuits}; the others: the best program of the open-model community runs). Top: the one-dimensional families, $|u(x)|$ against the square root of the noisy-state probability. Bottom: the two-dimensional families on their $16\times16$ grid, exact next to prepared. The error is the noisy-state error on this instance.}
\label{fig:families}
\end{figure}

\paragraph{The six families.} \Cref{fig:families} shows, for each family, the exact solution of hidden instance 0 and the state prepared by the best program found for it. The one-dimensional solutions are prepared to within 0.15 to 0.24; on the two-dimensional ones the states reproduce the large-scale structure of the field at 0.22 to 0.28, and no method, including brute force, does better with the gate budget that the noise allows.

\begin{figure}[t]\centering
\includegraphics[width=0.7\linewidth]{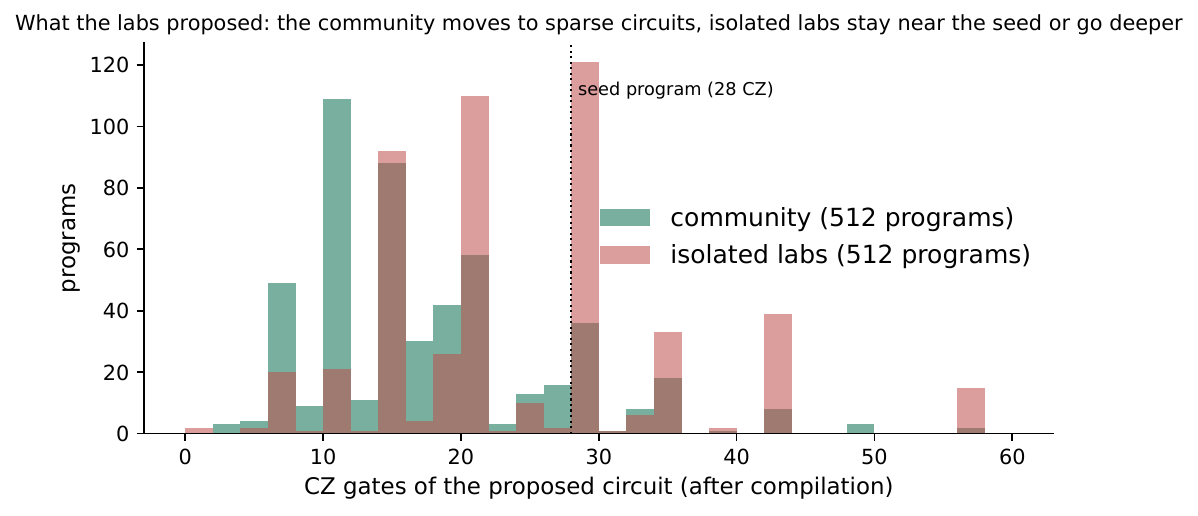}
\caption{First round: CZ count of every program proposed by the community and by the isolated labs over all problems and seeds.}
\label{fig:exploration}
\end{figure}

\paragraph{Exploration.} \Cref{fig:exploration} shows what the two arms proposed in the first round: the community moves to sparse circuits, the isolated labs stay near the 28-CZ seed or go deeper.

\begin{table}[t]\centering
\caption{Community against the same labs without community sharing (Gemma 4 31B, 8 labs, 32 new programs per run), all four rounds. Pairs; pairs in which the community's selected circuit is better, tied (difference at most $10^{-4}$) and worse (C--T--I); mean held-out error of each arm; brute force over the 48 ansatze; random search over 80 circuits and over the first 40, mean over the seeds of the replication rounds (24 on Poisson, 4 per other family, 2 on Darcy); and the best community circuit of the family on held-out seeds (on fresh instances). Every pair is listed in \cref{tab:pairs}.}
\label{tab:pool}
\footnotesize
\setlength{\tabcolsep}{3pt}
\begin{tabular}{lcccccccc}
\toprule
Family & pairs & C--T--I & community & isolated & brute force & random 80 & random 40 & best C (fresh) \\
\midrule
1D Poisson & 28 & 24--1--3 & 0.201 & 0.215 & 0.214 & 0.198 & 0.206 & 0.158 (0.149) \\
1D heat & 6 & 4--2--0 & 0.197 & 0.205 & 0.200 & 0.193 & 0.204 & 0.187 (0.193) \\
1D advection & 6 & 4--0--2 & 0.225 & 0.228 & 0.229 & 0.221 & 0.237 & 0.207 (0.279) \\
1D Burgers & 6 & 4--0--2 & 0.263 & 0.269 & 0.260 & 0.258 & 0.263 & 0.239 (0.240) \\
2D Poisson & 6 & 4--2--0 & 0.214 & 0.218 & 0.218 & 0.218 & 0.224 & 0.208 (0.231) \\
2D Darcy & 6 & 4--1--1 & 0.293 & 0.295 & 0.279 & 0.281 & 0.281 & 0.281 (0.298) \\
\midrule
All & 58 & 44--6--8 & 0.220 & 0.229 & & & & \\
\bottomrule
\end{tabular}

\end{table}

\subsection{Negative results: preconditioners and a coder model}\label{sec:negative}
Before the circuit rounds we ran two rounds, the first pre-registered, in which the labs wrote the \emph{preconditioner} instead: the coefficients of a polynomial $p$ of degree at most 32 applied to the normalized operator, with the circuit chosen from the alphabet. The results are negative in an informative way. The textbook Chebyshev minimax polynomial already makes Poisson solvable (error 0.009 at 8 qubits, against 0.84 for a truncated Neumann series), so the best the labs could do was rediscover it: Qwen3-Coder communities reached 0.82 to 0.93, a single Qwen3-Coder agent 0.029 in one of three seeds, and a Qwen3-Coder community of 16 labs with a spectral diagnostic 0.026 in one of three seeds. When a deterministic rule solves the problem and the alphabet is small enough for brute force, agents can at best rediscover. In the two circuit rounds with Qwen3-Coder (8 labs for 10 iterations and a single agent for 80, 3 seeds, two PDEs), neither arm beat brute force in any seed, and random search over 80 circuits beat both; started from the brute-force winner, the same labs never improved it in 80 proposals, while random mutants did (0.189 on the best seed against 0.214). The 10-qubit round of \cref{sec:scaling} and the two discovery-rate criteria of \cref{sec:community} are negative as well. \Cref{app:prereg} lists every round with its criterion and its verdict.

\FloatBarrier
\section{Limitations}\label{sec:limitations}
\paragraph{Evidence status.} The frontier-model result (\cref{sec:main}) comes from a pilot decided after the open-model rounds had failed and was not pre-registered; the design and its numbers are reproduced by two further independent samples, three in all, and, in pre-registered rounds, by two open communities, but the frontier model's rate of success at the first attempt rests on three samples. The ablation of community sharing is a sequential extension: each of its four rounds had its criterion written before it ran, but rounds two to four were planned after the previous results were known, so the pooled $p$-value over 58 pairs is weaker evidence than it looks and the per-round results, all in the same direction, are the safer reading. The clean 12-qubit result uses a harness whose optimizer tolerances were changed after the pre-registered run.
\paragraph{Scope.} The clear advantage is on 1D Poisson and, by transfer, on 1D heat; on the four other families the community's circuits tie with brute force or lose to it (Darcy, Burgers), and the design does not work in two dimensions. At 10 qubits the open labs find nothing. Selection on three instances overfits in about one run in ten (6 of 56 Poisson runs rise by more than 0.05 on fresh instances). Problems are small (8 to 12 qubits, 256 to 4{,}096 points), and hardware runs measure $|x_j|^2$ and one sign-sensitive basis, not the full state.
\paragraph{The classical preconditioner.} The textbook polynomial preconditioner does much of the work (on heat, 2D Poisson and Darcy it brings the operator close to a multiple of the identity, \cref{tab:lcu}) and its degree grows with $n$; its cost is not charged in the circuit rounds, and at scale it would require block encodings or quantum signal processing. The circuit rounds answer only which circuit prepares the solution well under noise once the system is well conditioned.
\paragraph{Cost and models.} Each frontier planner call took 13 to 84 minutes in our setting, which limited the pilot to one iteration per problem; the open models run locally, and the four ablation rounds (116 runs of 8 labs) took a few days of one workstation with one GPU. The discovery rate, about one run in ten, is too low to be demonstrated with 28 pairs per arm, and the ablation has 6 pairs on each family other than Poisson.
\paragraph{Towards a useful accuracy.} An error of 0.15 is not an engineering solution, and no near-term variational solver will replace a classical one on problems of this size. Two steps would lower the number without changing the method: zero-noise extrapolation, which we did not use (readout mitigation, which we did, changes the computational-basis fidelity by at most 0.002 and the sign-sensitive one by up to 0.03), and hardware with lower two-qubit error rates, which would let the agents spend the extra gates that halve the representation error. Two steps would make the state useful as it is: reading functionals of the solution (fluxes, averages, maxima) as observables instead of sampling all $2^n$ amplitudes, and using the block-constant state as the coarse-grid guess of a classical multigrid solver, which is what it already is.

\section{Conclusion}
A community of virtual labs that write quantum circuits as programs, scored under the calibrated noise of a real processor, discovered a five-gate circuit for VQLS that beats brute force and random search on held-out seeds and fresh instances, won on three IBM processors and, with and without readout mitigation on one of them, kept its error with the same five gates from 256 to 4{,}096 grid points. The labs stated the mechanism, and the frontier lab predicted the number before measuring it. With community sharing removed, the same labs with the same budget converge to the brute-force brickwall and rarely leave it: over 58 pre-registered seed pairs the community's circuit is better in 44, and every departure from the ceiling, including both rediscoveries of the five-gate design by an open model, happened in a community, through lineages in which one lab prunes, the next builds on the cited program and a third states the principle. We found that the community was not able to lower the mean error below a random search of the same size; its discoveries are rare, about one run in ten. Two cheap practices made these conclusions possible and we recommend them for any agentic search: re-evaluate every selected program on seeds and instances it was not selected on, and write the criterion of success before the run.

\subsubsection*{Reproducibility and AI use}
The harness, the pre-registration scripts, the per-round reports, the IBM job identifiers with their measured counts (second campaign: \texttt{db1hh7qvog1s73fi4lfg} and \texttt{db1t1a9re0kc7396qbog}), and the scripts that generate every figure and table are kept with the project; the code will be released with the final version. Language models are the object of study and are named in \cref{sec:method}. AI coding assistants were used to write and run code and scripts under the authors' direction; the authors reviewed every program, script and result in detail, and every number is produced by a script from the logged results.

\bibliographystyle{plainnat}
\bibliography{refs}

\clearpage
\appendix
\crefalias{section}{appendix}

\section{Harness and PDE families}\label{app:harness}
\paragraph{Systems.} Every family is discretized on $N=2^n$ points and normalized so that $\|A\|_2=1$ and $\|b\|_2=1$; the exact solution is the normalized $x=A^{-1}b$. 1D Poisson: second-order finite differences for $-u''=f$ on $(0,1)$ with homogeneous Dirichlet conditions, $f$ a sum of four sine and cosine modes with random decaying weights (condition number 26{,}768 at 8 qubits). 2D Darcy flow: $-\nabla\cdot(a\nabla u)=1$ on the unit square with a log-normal permeability of contrast up to about 2{,}000, five-point finite volumes with harmonic face averages on a $16\times16$ interior grid (condition numbers 740 to 6{,}750). 2D Poisson: five-point Laplacian on the same grid with smooth sources. 1D heat: one implicit Euler step $(I+cL_h)u=u_{\mathrm{old}}$, $c\in[0.5,4]$. 1D advection and 1D Burgers: one implicit upwind step on the periodic interval, Courant numbers in $[2,8]$ and $[0.5,2]$; Burgers is linearized at $u_{\mathrm{old}}$. Three hidden instances per family (instance seed 12345); the fresh-instance checks use instance seed 777.
\paragraph{Preconditioner.} Symmetric systems are left-preconditioned with $p(X)$, $X=A/\lambda_{\max}$ (after Jacobi scaling for Darcy), where $p$ is the degree-32 Chebyshev minimax polynomial for $1/x$ on $[\lambda_{\min}/\lambda_{\max},1]$, which brings the condition number of Poisson from 26{,}768 to 25 at 8 qubits; at 10 and 12 qubits the degree is 128 and 512 to keep it near 25. The non-symmetric advection and Burgers systems are well conditioned ($\kappa<20$) and are solved as they are.
\paragraph{The operator as a sum of unitaries.} VQLS takes $A$ as a linear combination of unitaries, $A=\sum_{l=1}^{L}c_lA_l$ (equation (1) of \citet{bravoprieto2023vqls}), because on a processor the cost is estimated from Hadamard tests on the pairs $(A_l,A_m)$, so $L$ sets the price of every cost evaluation. Every matrix on $n$ qubits has this form in the Pauli basis, with at most $4^n$ strings; the question is how many strings carry weight. \Cref{tab:lcu} counts them on the three hidden instances at 8 qubits, for the discretized operator $A$ and for the operator $A'$ that the worker solves after the fixed preconditioner. The Laplacians are sparse in this basis (31 strings for 2D Poisson, 256 for 1D Poisson), and decompositions into $O(n)$ simple unitaries are known for them~\citep{sato2021poisson,liu2021poisson}; the implicit heat step and the periodic upwind step inherit that structure, while Burgers and Darcy, whose coefficients vary in space, do not. The preconditioner changes the picture in two ways. On 1D Poisson, the degree-32 polynomial raises the count from 256 to 1{,}561 strings and leaves a genuine linear system (condition number 25, 55\% away from a multiple of the identity in Frobenius norm). On the well-conditioned families it brings $A'$ close to a multiple of the identity (within $10^{-7}$ on heat, 0.3\% on 2D Poisson and 0.1 to 4\% on Darcy), so the task that reaches the circuit is close to preparing the classically preconditioned right-hand side. In this study the decomposition is never formed: the worker evaluates the VQLS cost from the exact matrix on a statevector simulator, and the processors run only the trained circuit. The measurement cost that $L$ would impose on a hardware VQLS is therefore not charged, as the cost of the preconditioner is not (\cref{sec:limitations}).

\begin{table}[H]
\centering\small\setlength{\tabcolsep}{4pt}
\caption{Pauli-basis decomposition of the systems at 8 qubits ($4^8=65{,}536$ strings available), over the three hidden instances: strings with a nonzero coefficient (above $10^{-8}$ of the largest) and strings that carry 99.99\% of the squared Frobenius norm, for the discretized operator $A$ and for the preconditioned operator $A'$ that the worker solves. Advection and Burgers are not preconditioned.}
\label{tab:lcu}
\begin{tabular}{lrrrrrr}
\toprule
Family & $\kappa(A)$ & nonzero($A$) & 99.99\%($A$) & $\kappa(A')$ & nonzero($A'$) & 99.99\%($A'$) \\
\midrule
1D Poisson & 26{,}768 & 256 & 247 & 25 & 1{,}561 & 534 \\
1D heat & 6 to 16 & 256 & 241 to 245 & 1.0 & 1 to 15 & 1 \\
1D advection & 8 to 16 & 383 & 379 to 380 & -- & -- & -- \\
1D Burgers & 6 to 18 & 2{,}304 & 404 to 826 & -- & -- & -- \\
2D Poisson & 116 & 31 & 31 & 1.0 & 2{,}179 & 1 \\
2D Darcy & 739 to 6{,}746 & 1{,}280 & 931 to 1{,}003 & 1.0 to 1.2 & 32{,}556 to 32{,}763 & 1 to 7{,}659 \\
\bottomrule
\end{tabular}
\end{table}

\paragraph{Training and scoring.} VQLS with the global cost, exact statevector simulation with adjoint gradients, L-BFGS-B with the program's budget and restarts (default 1{,}000 iterations, 3 to 5 restarts), 600 seconds per instance. The trained circuit is transpiled (optimization level 1, seed 0) to the gate set $\{R_z,\sqrt{X},X,\mathrm{CZ}\}$ on the best linear chain of $n$ physical qubits of the device snapshot \texttt{FakeFez} of Qiskit~\citep{javadiabhari2024qiskit}, and simulated as a density matrix with depolarizing errors on one- and two-qubit gates and readout errors taken from the snapshot's calibration. Hardware jobs use the Sampler primitive: 10{,}000 shots and transpilation at optimization level 3 in the first campaign; 15{,}000 shots in the second, with the layout fixed to one chain of physical qubits (the best chain for the circuit with most two-qubit gates, no routing allowed, so that both circuits use the same qubits) and tensored readout mitigation from two calibration circuits measured in the same job.
\paragraph{Controls.} Brute-force grid: $\{$hea linear CX, brickwall, mps$\}\times\{1,\ldots,8\}$ layers $\times\{R_y,R_yR_z\}$, small initialization, global cost, L-BFGS $2000\times5$; selected at seed 900001 and re-evaluated at seeds 900002 to 900005. Random search: 80 circuits per seed from a generator of 1 to 8 layers with random rotation sets, random nearest-neighbor CZ or CX bricks and occasional long-range CZ. Mutants: 80 random one-to-three-edit mutants of the grid winner per seed.

\clearpage
\section{Rounds, criteria and verdicts}\label{app:prereg}
\begin{table}[H]\centering
\caption{Every round of the study. ``Pre-registered'' means the criterion was written into the launch script before the run.}
\label{tab:rounds}
\footnotesize
\setlength{\tabcolsep}{4pt}
\begin{tabular}{@{}>{\raggedright\arraybackslash}p{1.0cm}>{\raggedright\arraybackslash}p{3.5cm}>{\raggedright\arraybackslash}p{2.3cm}p{1.2cm}>{\raggedright\arraybackslash}p{4.5cm}@{}}
\toprule
Round & what the labs write & model & pre-reg. & verdict \\
\midrule
1 & polynomial preconditioner & Qwen3-Coder-30B & yes & fails: community beats a naive Neumann series in 1 of 3 Poisson seeds, loses to a single agent \\
2 & preconditioner, 16 labs $\times$ 16, spectral diagnostic & Qwen3-Coder-30B & no & Poisson 2 of 3 over naive, unstable; Darcy fails \\
3 & the circuit, IBM-noise objective & Qwen3-Coder-30B & yes & fails 0 of 3 against brute force; loses to random search \\
4 & the circuit, starting from the brute-force winner & Qwen3-Coder-30B & no & never improves it; random mutants do \\
5 (pilot) & the circuit & Claude Opus 5.5 & no & Poisson 0.156 (3 of 3 samples); Darcy 0.271 vs 0.279, ties \\
6 & the circuit, community vs isolated, 6 families, 16 pairs & Gemma 4 31B & yes & 8 wins, 4 ties, 4 losses of 16; criterion (12 wins) fails; Wilcoxon $p=0.055$ \\
7 & scaling of the recipe to 10 and 12 qubits & -- & yes & passes at 10; passes weakly at 12 (optimizer stalls); clean with post hoc tolerances \\
8 & ablation, replication 1: Poisson 12 seeds, Burgers 4 & Gemma 4 31B & yes & primary (discovery $\le 0.170$: community 2 of 12, isolated 0) fails; secondary paired 10--0--2 and 2--0--2 passes; pool of 32: 20--4--8, $p=0.002$ \\
9 & hardware with readout mitigation, 8 and 10 qubits, two bases & -- & n/a & agents' circuit wins 11 of 12 instance comparisons (\cref{tab:hardware}) \\
10 & ablation, replication 2: heat, advection, 2D Poisson 4 seeds, Darcy 2; transfer test & Gemma 4 31B & yes & primary (pool of 46, Wilcoxon) passes: 32--6--8, $p<10^{-4}$; round 12--2--0; transfer of the design: heat yes, the others no (``Poisson-specific'' as pre-registered) \\
11 & hardware: community circuit of seed 1003, Poisson design on heat & -- & n/a & 6 of 6 and 6 of 6 (\cref{tab:hardware}) \\
12 & ablation at 10 qubits, Poisson, 4 seeds & Gemma 4 31B & yes & fails: discovery ($\le 0.190$) 0 of 4 in both arms; paired 2 of 4; both arms above random search \\
13 & ablation, replication 3: Poisson 12 more seeds & Gemma 4 31B & yes & primary (generalizing discovery over 28 pairs: 2 vs 0, $p=0.25$) fails; secondary paired 12--0--0 passes; pool of 58: 44--6--8, $p<10^{-4}$ \\
\bottomrule
\end{tabular}
\end{table}

\section{The circuit}\label{app:circuit}
The first frontier program (\cref{fig:circ-agents}), verbatim in structure (angles trained by the harness): $R_y$ on qubits 6 and 5; CZ(6,5); $R_y$ on 6 and 5; $R_y$ on 7 and 4; CZ(7,6), CZ(5,4); $R_y$ on 7, 6, 5, 4; CZ(7,6), CZ(5,4); $R_y$ on 7, 6, 5, 4; $R_y$ on qubits 0 to 3. Qubit $q$ is bit $q$ of the grid index. The trained angles of the four fine qubits converge to $\pi/2$ ($1.571$, $1.573$, $1.575$, $1.582$ on instance 0), i.e.\ the $|+\rangle$ state, as the mechanism predicts. The OpenQASM~3 files of the trained circuits for the three instances, the device-transpiled versions and the exact solutions are kept with the project.

\clearpage
\section{All seed pairs of the ablation}\label{app:pairs}
\begin{table}[H]\centering
\caption{Every seed pair of the four rounds of \cref{sec:community}: held-out error (mean over optimizer seeds 900002 to 900005) of the circuit selected by the community and by the isolated labs, bold for the better arm (a tie is a difference of at most $10^{-4}$); the random-search controls of the seed (best of 80 and of the first 40 random circuits, selected on the run seed and re-evaluated on the held-out seeds; the first round has no per-seed control); and the error of both selected circuits on three fresh PDE instances (instance seed 777). Run: night 2 is the first round, parts 1, 2 and 4 the replications (rounds 6, 8, 10 and 13 of \cref{tab:rounds}).}
\label{tab:pairs}
\scriptsize
\setlength{\tabcolsep}{4pt}
\begin{tabular}{llrcccccc}
\toprule
Family & run & seed & community & isolated & random 80 & random 40 & fresh C & fresh I \\
\midrule
1D Poisson & night 2 & 42 & 0.2140 & \textbf{0.2133} & -- & -- & 0.204 & 0.208 \\
1D Poisson & night 2 & 137 & 0.2140 & 0.2139 & -- & -- & 0.207 & 0.206 \\
1D Poisson & night 2 & 314 & \textbf{0.2043} & 0.2133 & -- & -- & 0.196 & 0.208 \\
1D Poisson & night 2 & 2024 & \textbf{0.1578} & 0.2133 & -- & -- & 0.149 & 0.208 \\
1D Poisson & part 1 & 1001 & \textbf{0.2060} & 0.2139 & 0.209 & 0.213 & 0.195 & 0.209 \\
1D Poisson & part 1 & 1002 & \textbf{0.1783} & 0.2045 & 0.188 & 0.237 & 0.181 & 0.203 \\
1D Poisson & part 1 & 1003 & \textbf{0.1682} & 0.2137 & 0.218 & 0.218 & 0.161 & 0.205 \\
1D Poisson & part 1 & 1004 & 0.1919 & \textbf{0.1897} & 0.207 & 0.229 & 0.185 & 0.286 \\
1D Poisson & part 1 & 1005 & 0.2354 & \textbf{0.2134} & 0.191 & 0.191 & 0.223 & 0.209 \\
1D Poisson & part 1 & 1006 & \textbf{0.2142} & 0.2153 & 0.192 & 0.192 & 0.206 & 0.316 \\
1D Poisson & part 1 & 1007 & \textbf{0.2076} & 0.2126 & 0.184 & 0.214 & 0.204 & 0.208 \\
1D Poisson & part 1 & 1008 & \textbf{0.1957} & 0.2133 & 0.199 & 0.203 & 0.294 & 0.208 \\
1D Poisson & part 1 & 1009 & \textbf{0.2058} & 0.2133 & 0.187 & 0.187 & 0.196 & 0.208 \\
1D Poisson & part 1 & 1010 & \textbf{0.1791} & 0.2133 & 0.183 & 0.183 & 0.280 & 0.208 \\
1D Poisson & part 1 & 1011 & \textbf{0.2043} & 0.2133 & 0.192 & 0.224 & 0.197 & 0.208 \\
1D Poisson & part 1 & 1012 & \textbf{0.1700} & 0.2137 & 0.192 & 0.192 & 0.273 & 0.205 \\
1D Poisson & part 4 & 2001 & \textbf{0.2122} & 0.2133 & 0.211 & 0.222 & 0.204 & 0.208 \\
1D Poisson & part 4 & 2002 & \textbf{0.2042} & 0.2133 & 0.172 & 0.172 & 0.199 & 0.208 \\
1D Poisson & part 4 & 2003 & \textbf{0.2039} & 0.2133 & 0.217 & 0.217 & 0.196 & 0.208 \\
1D Poisson & part 4 & 2004 & \textbf{0.2041} & 0.2142 & 0.204 & 0.204 & 0.197 & 0.204 \\
1D Poisson & part 4 & 2005 & \textbf{0.2110} & 0.2133 & 0.218 & 0.227 & 0.209 & 0.208 \\
1D Poisson & part 4 & 2006 & \textbf{0.1919} & 0.2133 & 0.214 & 0.216 & 0.185 & 0.208 \\
1D Poisson & part 4 & 2007 & \textbf{0.2070} & 0.2361 & 0.195 & 0.195 & 0.202 & 0.236 \\
1D Poisson & part 4 & 2008 & \textbf{0.2326} & 0.2361 & 0.199 & 0.213 & 0.332 & 0.236 \\
1D Poisson & part 4 & 2009 & \textbf{0.2084} & 0.2133 & 0.195 & 0.195 & 0.205 & 0.208 \\
1D Poisson & part 4 & 2010 & \textbf{0.1976} & 0.2405 & 0.201 & 0.202 & 0.200 & 0.232 \\
1D Poisson & part 4 & 2011 & \textbf{0.1987} & 0.2121 & 0.198 & 0.198 & 0.195 & 0.207 \\
1D Poisson & part 4 & 2012 & \textbf{0.2042} & 0.2134 & 0.192 & 0.192 & 0.199 & 0.209 \\
\midrule
1D heat & night 2 & 42 & 0.1998 & 0.1998 & -- & -- & 0.208 & 0.208 \\
1D heat & night 2 & 137 & \textbf{0.1954} & 0.2286 & -- & -- & 0.204 & 0.229 \\
1D heat & part 2 & 1001 & \textbf{0.1995} & 0.1998 & 0.201 & 0.201 & 0.204 & 0.208 \\
1D heat & part 2 & 1002 & \textbf{0.1995} & 0.1997 & 0.184 & 0.209 & 0.209 & 0.208 \\
1D heat & part 2 & 1003 & 0.1998 & 0.1998 & 0.195 & 0.195 & 0.208 & 0.208 \\
1D heat & part 2 & 1004 & \textbf{0.1868} & 0.2000 & 0.193 & 0.209 & 0.193 & 0.206 \\
\midrule
1D advection & night 2 & 42 & 0.2291 & \textbf{0.2234} & -- & -- & 0.285 & 0.259 \\
1D advection & night 2 & 137 & 0.2316 & \textbf{0.2290} & -- & -- & 0.290 & 0.291 \\
1D advection & part 2 & 1001 & \textbf{0.2271} & 0.2290 & 0.226 & 0.237 & 0.292 & 0.291 \\
1D advection & part 2 & 1002 & \textbf{0.2271} & 0.2290 & 0.221 & 0.227 & 0.292 & 0.389 \\
1D advection & part 2 & 1003 & \textbf{0.2283} & 0.2293 & 0.221 & 0.268 & 0.286 & 0.286 \\
1D advection & part 2 & 1004 & \textbf{0.2067} & 0.2291 & 0.216 & 0.216 & 0.279 & 0.290 \\
\midrule
1D Burgers & night 2 & 42 & \textbf{0.2646} & 0.2709 & -- & -- & 0.263 & 0.256 \\
1D Burgers & night 2 & 137 & \textbf{0.2390} & 0.2650 & -- & -- & 0.240 & 0.253 \\
1D Burgers & part 1 & 1001 & \textbf{0.2587} & 0.2638 & 0.253 & 0.253 & 0.244 & 0.253 \\
1D Burgers & part 1 & 1002 & 0.2692 & \textbf{0.2638} & 0.257 & 0.274 & 0.258 & 0.253 \\
1D Burgers & part 1 & 1003 & \textbf{0.2753} & 0.2804 & 0.271 & 0.272 & 0.252 & 0.254 \\
1D Burgers & part 1 & 1004 & 0.2685 & \textbf{0.2672} & 0.252 & 0.252 & 0.257 & 0.247 \\
\midrule
2D Poisson & night 2 & 42 & \textbf{0.2179} & 0.2184 & -- & -- & 0.240 & 0.241 \\
2D Poisson & night 2 & 137 & 0.2184 & 0.2184 & -- & -- & 0.241 & 0.241 \\
2D Poisson & part 2 & 1001 & \textbf{0.2078} & 0.2184 & 0.218 & 0.218 & 0.231 & 0.240 \\
2D Poisson & part 2 & 1002 & \textbf{0.2143} & 0.2184 & 0.218 & 0.222 & 0.237 & 0.241 \\
2D Poisson & part 2 & 1003 & \textbf{0.2089} & 0.2147 & 0.230 & 0.230 & 0.228 & 0.238 \\
2D Poisson & part 2 & 1004 & 0.2184 & 0.2184 & 0.206 & 0.224 & 0.241 & 0.241 \\
\midrule
2D Darcy & night 2 & 42 & \textbf{0.2806} & 0.2973 & -- & -- & 0.298 & 0.311 \\
2D Darcy & night 2 & 137 & \textbf{0.2881} & 0.2973 & -- & -- & 0.308 & 0.311 \\
2D Darcy & night 2 & 314 & 0.3140 & \textbf{0.2922} & -- & -- & 0.319 & 0.305 \\
2D Darcy & night 2 & 2024 & 0.2973 & 0.2973 & -- & -- & 0.311 & 0.311 \\
2D Darcy & part 2 & 1001 & \textbf{0.2918} & 0.2944 & 0.280 & 0.280 & 0.304 & 0.301 \\
2D Darcy & part 2 & 1002 & \textbf{0.2880} & 0.2922 & 0.282 & 0.282 & 0.297 & 0.305 \\
\bottomrule
\end{tabular}

\end{table}

\end{document}